\pdfoutput=1
\documentclass{article}
\usepackage{arxiv}

\usepackage[T1]{fontenc}
\usepackage{amsmath,amssymb,bm}
\usepackage{nicefrac}
\usepackage{microtype}
\usepackage{graphicx}
\usepackage{xcolor}
\usepackage{booktabs}
\usepackage[numbers,sort&compress]{natbib}
\usepackage[colorlinks=true,linkcolor=blue,citecolor=blue,urlcolor=blue]{hyperref}

\graphicspath{{figs/}}

\newcommand{\vv}[1]{\boldsymbol{#1}}
\newcommand{\R}{\mathbb{R}}
\newcommand{\norm}[1]{\left\|#1\right\|}
\newcommand{\given}{\,|\,}

\title{Radiographic Material Reconstruction via Geometric Inference and Bayesian
Uncertainty Quantification}

\author{
  Joy Mueller \\
  Computational Physical Science and UQ\\
  Sandia National Laboratories\\
  Livermore, CA \\
  \texttt{jnmuell@sandia.gov} \\
  \And
  Peter Lalor \\
  Applied Radiation \& Detection\\
  Pacific Northwest National Laboratory\\
  Richland, WA \\
  \texttt{peterwlalor@gmail.com} \\
  \AND
  Logan Somoza \\
  Computational Physical Science and UQ\\
  Sandia National Laboratories\\
  Livermore, CA \\
  \texttt{logansomoza@gmail.com} \\
  \And
  Curtis Michels \\
  Applied Radiation \& Detection\\
  Pacific Northwest National Laboratory\\
  Richland, WA \\
  \texttt{curtis.michels@pnnl.gov} \\
  \AND
  Benjamin S. McDonald \\
  Applied Radiation \& Detection\\
  Pacific Northwest National Laboratory\\
  Richland, WA \\
  \texttt{benjamin.mcdonald@pnnl.gov} \\
  \And
  Chengkun Huang \\
  Theoretical Division\\
  Los Alamos National Laboratory\\
  Los Alamos, NM \\
  \texttt{huangck@lanl.gov} \\
  \AND
  Andrew J. Gilbert \\
  Applied Radiation \& Detection\\
  Pacific Northwest National Laboratory\\
  Richland, WA \\
  \texttt{andrew.gilbert@pnnl.gov} \\
  \And
  Khachik Sargsyan \\
  Computational Physical Science and UQ\\
  Sandia National Laboratories\\
  Livermore, CA \\
  \texttt{ksargsy@sandia.gov} \\
}

\renewcommand{\shorttitle}{Radiographic Material Reconstruction via Bayesian UQ}
\date{}

\hypersetup{
pdftitle={Radiographic Material Reconstruction via Geometric Inference and Bayesian Uncertainty Quantification},
pdfauthor={Joy Mueller, Peter Lalor, Logan Somoza, Curtis Michels, Benjamin S. McDonald, Chengkun Huang, Andrew J. Gilbert, Khachik Sargsyan},
pdfkeywords={Radiography, Material identification, Bayesian inference, Uncertainty quantification, Inverse problems, Geometric reparameterization, Identifiability, Multimodal radiography},
}

\begin{document}
\maketitle

\begin{abstract}
Interrogating an opaque object with more than one radiographic beam makes it
possible to identify the materials inside, not only their shape. This inversion
is ill-posed, and the solution often does not carry quantification of
uncertainties. We pose this inverse problem as Bayesian inference over a
geometric description of the object rather than a dense per-pixel density field.
The forward model is polychromatic and corrected for scatter and blur. Adaptive
Markov chain Monte Carlo samples the posterior and helps the deterministic
optimization find the optimum a blind multistart often misses. We apply the
method to a stainless-steel and a polyethylene annulus, each imaged with two
X-ray beams and one neutron beam. The study varies the detector resolution, the
residual weighting and the beam combination.

The Bayesian posterior distribution reveals several features of the problem that
the deterministic optimization cannot. For the steel annulus, the data fixes
its inner radius but not how air and polyethylene divide the space inside.
Neither finer pixels nor more beams break this degeneracy, which follows the
material layout and largely disappears for the polyethylene annulus. The neutron
adds little to the steel radii but roughly halves the uncertainty on the
polyethylene outer radius, while inflating both heights through an unmodeled
pedestal. Credible intervals narrow with resolution while the model--data
disagreement does not, so model error rather than data amount sets the floor,
and further gains likely require a better forward model or improved modeling of
model-error uncertainties rather than more measurements.
\end{abstract}


\section{Introduction}

Radiography probes the interior of opaque objects. A source irradiates the
object with high-energy photons or neutrons, and a pixelated detector records
the attenuated flux. The resulting image encodes the integrated areal
density of each material along each source-to-pixel ray.
Because of the ability to interrogate the internal structure of an object without opening it, radiography is widely used in the medical, security, and quality assurance fields.

While X-ray radiography is most adept at viewing shapes, \emph{e.g.}, knives and guns, material discrimination with X-ray radiography is possible by interrogating an object with two X-ray spectra, which was first pioneered in the medical field for discrimination between bone and tissue \cite{mazess1990}.
These methods are now ubiquitous in security inspections for detection of drugs, explosives, and high-atomic-number materials \cite{chen2007, moulin, runkle2009, runkle2012}.

A fundamental limitation of material discrimination with X-ray radiography is that X-ray attenuation coefficients are very similar over a wide range of energies. This lack of uniqueness is exacerbated by the fact that X-ray imaging systems do not typically use monoenergetic sources, so the measurement is effectively an average over a wide energy range. While energy-sensitive X-ray radiography detectors using cadmium telluride (CdTe) and cadmium zinc telluride (CZT) semiconductors 
are being developed \cite{veale2012, ballabriga2013, jones2022}, these detectors are not well-suited for high-energy radiography, where efficiency is low and charge sharing becomes particularly problematic. Another option for improving material discrimination is to add a second imaging modality, such as neutron radiography. This has been shown to improve material discrimination in some cases \cite{cutmore2010, van-liew2015, watson2022, gilbert2025}.
In particular, Gilbert et al.~\cite{gilbert2025} combined X-ray and neutron
radiographs acquired with the system used in this work, and reconstructed the
per-pixel material densities by least squares with optional total-variation
regularization.

Recovering the material geometry and composition from high-energy ($\sim$MeV), dual-energy radiography is generally an ill-posed inverse problem that could benefit from structural assumptions.
Further, quantitative information extracted from data is not typically paired with rigorous uncertainty quantification. Though numerical methods, such as the Fisher information can be used to estimate these uncertainties \cite{roessl2009}, these numerical estimates capture only bounds on the uncertainties.

Treating the inversion probabilistically rather than as a single optimization is
a well-developed idea. In the Bayesian formulation of an inverse problem the
unknowns are random variables, the measurement model supplies a likelihood, and
what is returned is a posterior distribution rather than a point estimate~\cite{kaipio2005, tarantola2005, stuart2010}. The appeal for radiography is
direct: a posterior carries the correlations between parameters, supports
credible intervals on derived quantities such as a shell thickness, and
propagates that uncertainty to anything computed from the parameters. A point
estimate can of course be pushed through the same map, and routinely is. What
this does not provide is any measure of confidence in the result, nor the
parameter correlations that determine how an error in one dimension offsets an
error in another.

Radiography was in fact an early application of this idea. The Bayes Inference
Engine by Cunningham et al.~\cite{cunningham1995} lets an analyst define a radiographic
measurement model together with a \emph{geometric} model of the object, then
infers the object's shape parameters directly from a limited number of
radiographs, with confidence intervals on the recovered geometry and likelihood
comparison between competing hypotheses. This work largely builds on that framework with three decades of additional machinery:
differentiable forward models, adaptive sampling, and enough computation to
replace a maximum a posteriori point with the distribution around it.

What has kept such treatments from becoming routine is dimension. A
reconstruction posed over per-pixel or per-voxel densities carries
$10^4$--$10^6$ unknowns, and while problems of that size can be regularized and
optimized, sampling them is a different matter. Two main approaches recur in the literature. One is to keep the
field but make the sampler dimension-robust, as in the infinite-dimensional
formulation of Zhou et al.~\cite{zhou2019} for Poisson-data reconstruction, which also
introduces a positivity-preserving reparameterization closely analogous to the
one used here. The other is to reduce the dimension before sampling. Level-set
methods make the interfaces themselves the unknowns
\cite{iglesias2015}, and parametric level sets reduce the problem further by
expanding that interface in a small basis \cite{aghasi2011}. Closest to the
present approach, Meles et al.~\cite{meles2022} replace a fine-scale tomographic
parameterization by a low-dimensional one derived from prior knowledge,
explicitly to improve identifiability and make the inversion tractable. The
distinction here is that the low-dimensional description we adopt is not a
learned or truncated basis but the object's own construction, a small set of
radii, shell thicknesses, and a height. Its coordinates therefore carry physical
meaning directly and need no reconstruction step to interpret.

Within radiography and computed tomography, probabilistic treatments have so
far been applied more often to the acquisition than to the material content.
For instance, Pedersen et al.~\cite{pedersen2022} estimate the projection
geometry jointly with the image. Quantitative material discrimination, by contrast, remains
largely deterministic. Where uncertainty is reported, it is usually the
Fisher-information bound noted above, evaluated under a Gaussian assumption.
Such bounds can indeed mislead. In a closely analogous retrieval problem,
Leung et al.~\cite{leung2023} ran full Markov chain Monte Carlo (MCMC) sampling
against the operational Gaussian method and found non-Gaussian structure that
the approximation had hidden. This is the concern that motivates sampling the full posterior here
rather than characterizing it by its curvature at the mode.

Machine learning has moved quickly on the reconstruction side, with learned
post-processing, regularizers and
plug-and-play denoisers now benchmarked against one another on real
tomographic data \cite{kiss2024}. These methods target image quality, and
calibrated uncertainty on a derived physical dimension is not usually what they
report. Closer to the present problem, Nguyen et al.~\cite{nguyen2026} identify
shielding materials from multi-probe data by supervised classification.
Together with Nguyen-Fotiadis et al.~\cite{bayesfuse2025}, they argue that
radiographic inversion only appears continuous, since each voxel is drawn from
a small known material set. Both works therefore recast it as discrete
per-voxel classification with calibrated uncertainty. We reach a similar conclusion about dense continuous fields from the opposite
direction. We replace the field with a continuous but very low-dimensional
geometric description, which keeps the quantities of interest (radii,
thicknesses and a height) as the objects of inference. 

This work extends the per-pixel reconstruction of Gilbert
et al.~\cite{gilbert2025} in three ways.
\textbf{(i)} A \emph{geometric reparameterization} replaces the field of
per-pixel densities (\emph{e.g.}, $28{,}800$ unknowns for a $120\times120$ image
with two materials) by six physically interpretable shape parameters, making the
inverse problem well-posed without explicit regularization and bringing the
posterior within computational reach.
\textbf{(ii)} A full \emph{Bayesian} treatment returns the joint posterior over
the six parameters, credible intervals on derived quantities, and push-forward
uncertainty in the reconstructed density fields; the sampler also supplies the
starting points that make the deterministic optimum reliable.
\textbf{(iii)} We \emph{characterize what the measurement determines} through a systematic study of three detector resolutions, several
residual weightings and seven inspection subsets, applied to two annular targets
of contrasting composition with every configuration sampled from five
independent chains; this separates parameter combinations the data leaves open
from offsets due to model error. The result is an end-to-end inference pipeline,
demonstrated on annular objects measured in a multimodal (X-ray and neutron)
radiography experiment.
The underlying message is that the posterior, rather than a point estimate,
reveals which features of the object a multimodal measurement determines. In the
present case, the dominant degeneracy is set by the material layout rather than
by the number of pixels or beams. The value of each beam changes with the
object, and model error rather than data volume limits the accuracy.

This paper is organized as follows. Section~\ref{sec:data} describes the
dual-mode radiography system and the measurements it produced.
Section~\ref{sec:fwd} develops the forward model. It covers the geometric
description of the object, the ray-tracing map that turns its shape parameters
into per-pixel areal densities, the polychromatic attenuation and detector
response that turn those densities into a radiograph, and the smooth
reparameterization that enforces positivity. Section~\ref{sec:inf}
presents the inference, including the deterministic solve, the prior and how it
transforms under the reparameterization, the choice of residual weighting, the
sampling strategy and the posterior push-forward. Section~\ref{sec:results}
reports two demonstrations, the difficulty of the deterministic solve, a discovered 
non-identifiability ridge, the weighting and resolution studies, the contribution of
each inspection, and a second target. Finally, Section~\ref{sec:concl} summarizes the 
findings and concludes. We relegated additional details and analyses to 
Supplementary Materials.

\section{Experimental Data}\label{sec:data}

A dual-mode radiography system has been constructed to acquire data with X-ray and neutron radiography systems. 
X-rays were produced with the JME PBX7.5M betatron at 4 MVp and 7.5 MVp.
The term ``MVp'' refers to the potential voltage that the electrons are accelerated to in the betatron, corresponding to the maximum X-ray energy produced in the resulting bremsstrahlung spectrum.
The 4 MVp exposures had no filter, while the 7.5 MVp exposures were filtered with 1.27 cm of lead. 
The beam energies and filtration were selected via a Cram\'er--Rao Lower
Bound (CRLB) analysis that minimizes the theoretical variance of any
unbiased material-thickness estimator~\cite{gilbert2025, roessl2009}.
The X-ray detector used was the Varex 4343HE, which has a gadolinium oxysulfide scintillator, an active area of 42.7 cm $\times$ 42.7 cm, and a 139 µm pixel pitch. 

The custom neutron radiography system used a deuterium-tritium (DT) neutron source, the ThermoFisher API 120 DT, which produces monoenergetic 14.1 MeV neutrons. This associated particle imaging (API) system tracks the direction and timing
of the coincident alpha particle in the DT reaction. This information can be
used to electronically collimate the neutrons incident on the neutron detector,
considerably reducing the detected scattered radiation in the neutron
radiograph.
The neutron detector was a 30 $\times$ 30 pixel array with 1 cm $\times$ 1 cm $\times$ 5-cm pitch polyvinyltoluene (PVT) scintillator pixels. The pixels are read out with four photomultiplier tubes,
and the position of each detection is determined with Anger logic. 

Overall, three inspections spanning two imaging modalities are available for
inference, namely two X-ray inspections at different energies and one neutron
inspection.
Table~\ref{tab:modalities} collects their configurations, together with the
short labels used to identify them throughout the rest of this work.

\begin{table}[h!]
\centering
\caption{The three radiographic inspections. Both X-ray inspections use the
same betatron and the same detector and differ only in electron energy and
beam filtration. The neutron detector is a $30\times30$ array, which is why
any inspection set containing neutron data is analyzed at that resolution
(Section~\ref{sec:results}), while the X-ray images support up to
$120\times120$.}
\label{tab:modalities}
\begin{tabular}{llllc}
\toprule
Label & Beam & Filter & Detector & Image size \\
\midrule
4~MVp   & 4~MV bremsstrahlung      & none        & Varex 4343HE & up to $120\times120$ \\
7.5~MVp & 7.5~MV bremsstrahlung    & 1.27~cm Pb  & Varex 4343HE & up to $120\times120$ \\
neutron & 14.1~MeV monoenergetic, DT & ---       & PVT array    & $30\times30$ \\
\bottomrule
\end{tabular}
\end{table}

The X-ray and neutron images were registered before input to the inference algorithm through the use of a four-sphere fiducial. 
More details of the radiography systems used in this work can be found in \cite{gilbert2025}. More details on the neutron API system can be found in \cite{heath2022, heath2024}.

\begin{figure}[h!]
\centering
\includegraphics[width=0.3\textwidth]{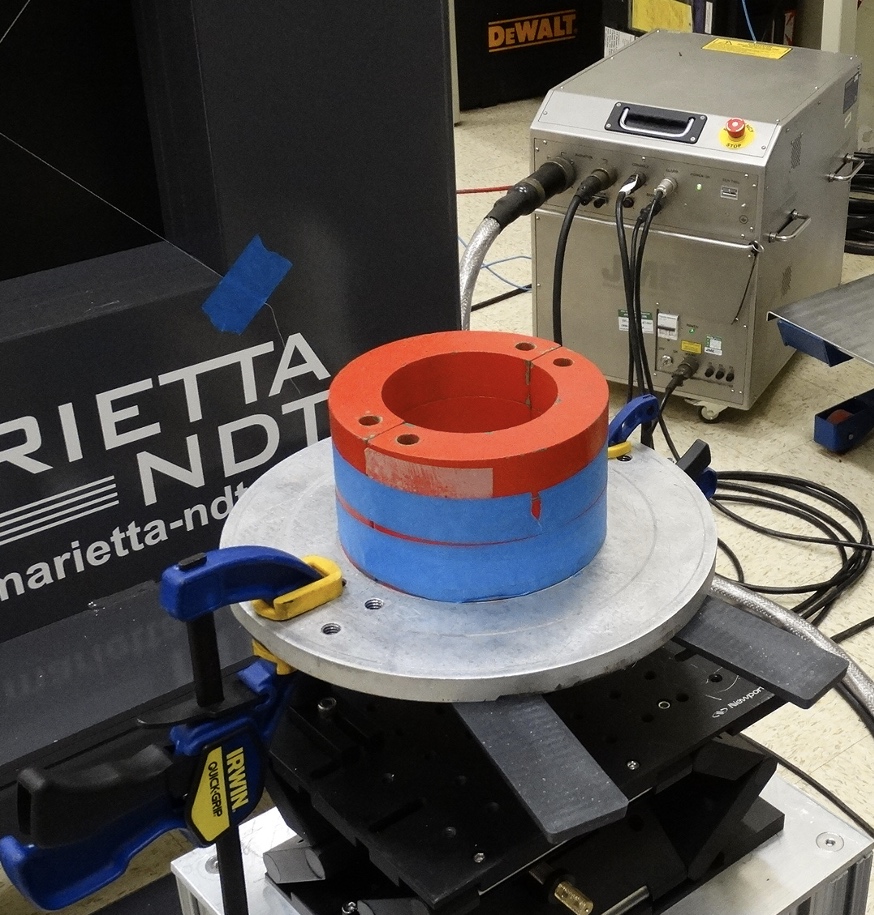}
\caption{The stainless-steel annulus on its mounting plate in the measurement
setup. The mounting holes are visible on the top face.}
\label{fig:setup}
\end{figure}

An annular material configuration was selected to test the methods developed here.
Two annuli were interrogated, one of stainless steel (SS-316) and one of polyethylene (poly).
Both have inner and outer radii of 4.2 cm and 6.6 cm, respectively, while
their heights are 7.62 cm for the stainless-steel annulus and 10.16 cm for the
polyethylene one. Figure~\ref{fig:setup} shows the stainless-steel annulus in
the measurement setup.

\begin{figure}[h!]
\centering
\includegraphics[width=0.82\textwidth]{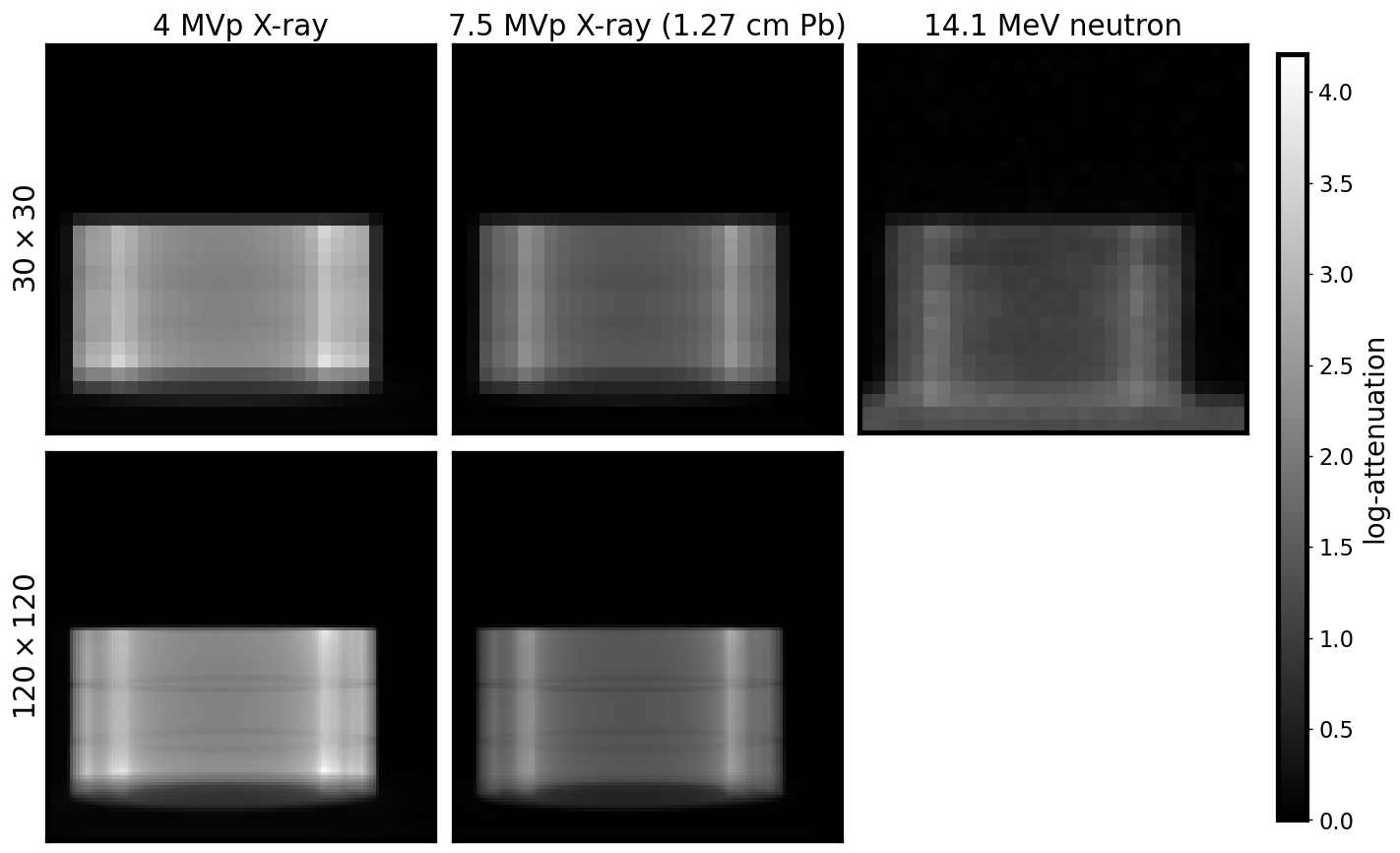}
\caption{Measured log-attenuation data $\mathbf{d}$ for the stainless-steel annulus,
on a common grayscale. Top row: all three inspections at $30\times30$, the resolution of the neutron detector and therefore the resolution at which
inspections are combined. Bottom row: the same two X-ray inspections at the resolution of $120\times120$ at which there is no neutron counterpart. The finer sampling resolves the shell walls and the
axial structure that the $30\times30$ images only suggest.}
\label{fig:data3}
\end{figure}

The three measurements are shown in Figure~\ref{fig:data3}. All three
resolve the annulus walls as bright vertical bands, and these walls determine
the geometry. The interior and the surrounding background carry almost no
geometric information. The neutron image is visibly noisier and has a much
coarser pixel pitch. However, the materials attenuate neutrons differently
from X-rays, which makes the second modality complementary rather than
redundant.

The inference operates on these log-attenuation images directly. Each
measurement is assigned a standard deviation $\sigma_k(i,j)$ at each detector 
pixel $(i,j)$, collected into a
diagonal covariance $\Sigma = \mathrm{diag}(\vv{\sigma}^2)$, so measurements
are treated as mutually independent. It is worth noting at the outset that
$\Sigma$ here is not an estimate of the measurement noise. The dominant error
in these images is model error, not counting statistics. What $\Sigma$
actually controls is which pixels the fit listens to, and that is a modeling
choice rather than a property of the data. Because the same $\Sigma$ defines
both the deterministic objective and the Bayesian likelihood, we defer it to
Section~\ref{ssec:weighting}, where the two are introduced together.

\section{Forward Model}\label{sec:fwd}

\subsection{Geometric Reparameterization}\label{ssec:geom}\label{sec:g2r}

The unknown quantities of interest are the areal-density fields
$\rho_m(i,j)$ (g/cm$^2$) for each material $m$ at each detector pixel $(i,j)$.
For a structured object whose geometry class is known a priori, the per-pixel densities are
entirely determined by a small number of shape parameters, 
allowing for a \emph{geometric reparameterization}. Such a reparameterization 
maps the shape parameters to the pixel fields via an analytic ray-tracing map.
It drastically reduces the inference dimension, enforces physical constraints
and effectively regularizes the problem. The dimension reduction is also what
makes the Bayesian treatment of Section~\ref{sec:bayes} practical. Sampling a posterior is feasible over six parameters, but not over the full field due to high dimensionality of the latter.

Both annuli are described by one geometric model, which we call the
\emph{double annulus}. It is a finite cylinder of a single height with an air
core, an inner polyethylene shell and an outer SS-316 shell. Its geometry is described by six scalar parameters:
\begin{equation}\label{eq:phi}
    \vv{\theta} = [r_0,\;\Delta_1,\;\Delta_2,\;H,\;c_y,\;c_z].
\end{equation}
The three cylindrical boundary radii follow from a cumulative sum,
\begin{equation}\label{eq:radii}
    r_0, \qquad
    r_1 = r_0 + \Delta_1, \qquad
    r_2 = r_0 + \Delta_1 + \Delta_2,
\end{equation}
which automatically enforces the ordering $r_0 \leq r_1 \leq r_2$ whenever $\Delta_1, \Delta_2 \geq 0$.
The remaining parameters are the cylinder height $H$ and the
vertical and horizontal center offsets $(c_y, c_z)$ of the
cylinder axis relative to the nominal beam axis.
Table~\ref{tab:phi} summarizes the 6 geometric parameters.
Each measured annulus is a special case of this model, with $\Delta_1 = 0$ for the
steel annulus and $\Delta_2 = 0$ for the polyethylene one. Neither thickness is
fixed to zero in the inference, so we let the data decide which shells are present.

\begin{table}[h]
\centering
\caption{Geometric parameters and their physical meaning.}
\label{tab:phi}
\begin{tabular}{cllcc}
\toprule
Parameter & Description \\
\midrule
$r_0$      & Air core radius          \\
$\Delta_1$ & Poly shell thickness      \\
$\Delta_2$ & SS-316 shell thickness   \\
$H$        & Cylinder height          \\
$c_y$      & Vertical center offset   \\
$c_z$      & Horizontal center offset \\
\bottomrule
\end{tabular}
\end{table}

\begin{figure}[h!]
\centering
\includegraphics[width=\textwidth]{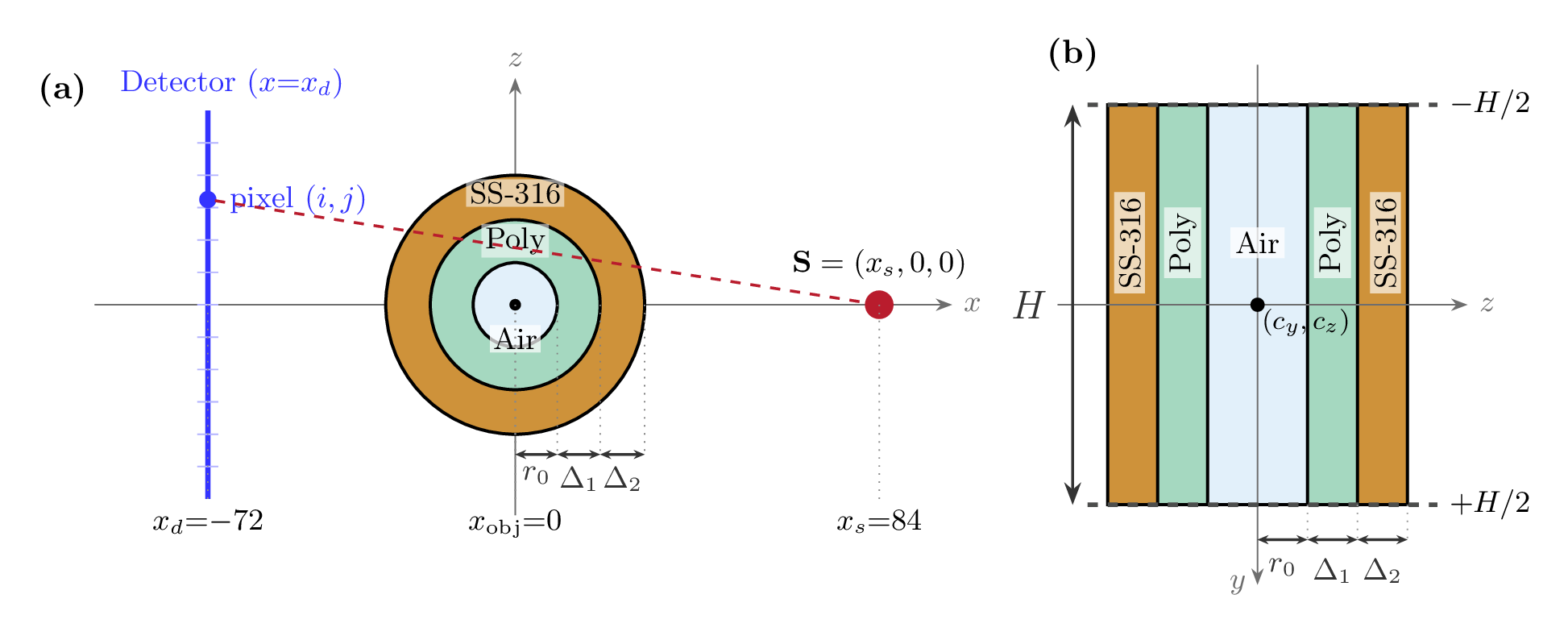}
\caption{Measurement geometry.
\textbf{(a)} Top view in the $xz$-plane (cylinder axis $\hat{y}$ into the
page). The circular cross-section of the cylinder shows radii
$r_0$, $r_1 = r_0{+}\Delta_1$, $r_2 = r_1{+}\Delta_2$
(blue\,=\,air, green\,=\,poly, amber\,=\,SS-316). The model has both shells;
each measured annulus has only one of them.
The dashed line is the ray from source $\mathbf{S}$ to pixel $(i,j)$. The forward model integrates the chord that this ray cuts through each shell
(Section~\ref{ssec:geom}).
\textbf{(b)} Longitudinal section in the $yz$-plane (looking along
$-\hat{x}$). The cylinder axis $\hat{y}$ is vertical, and $H$ is the
span between the dashed cap planes at $y = \pm H/2$.}
\label{fig:geometry}
\end{figure}

Figure~\ref{fig:geometry} illustrates the measurement geometry.
A point source is located at $\mathbf{S}=(x_s,0,0)$ with $x_s = 84$~cm.
The cylinder is centered at $(x_\text{obj}, c_y, c_z) = (0, c_y, c_z)$
and the detector plane is at $x = x_d = -72$~cm.
The cylinder axis is parallel to axis $\hat{y}$.

For each detector pixel $(i,j)$ and each shell $m$, the \emph{areal density}
$\rho_m(i,j)$ (g/cm$^2$) is obtained by intersecting the ray
$\mathbf{P}(t) = \mathbf{S}_\text{oc} + t\,\mathbf{v}$,\; $t\in[0,1]$,
with the concentric cylindrical shells.
Here $\mathbf{S}_\text{oc} = (x_s, -c_y, -c_z)$ is the source position in
the object-centered frame and $\mathbf{v} = (x_d - x_s,\, y_{ij},\, z_{ij})$
is the ray direction. The detector pixel world coordinates are
$y_{ij} = (i+\tfrac{1}{2}-\tfrac{N_\text{h}}{2})\,s$ and
$z_{ij} = (j+\tfrac{1}{2}-\tfrac{N_\text{w}}{2})\,s$,
where $s$ is the pixel pitch in cm and $N_\text{h}$ and $N_\text{w}$ are the 
number of pixels in height and width, respectively.

The overall geometry map $\mathcal{G}$ is built in three stages: cylinder-wall
intersection, cap-plane clipping, and onion-peeling shell differencing as described below.

\emph{Cylinder wall intersection:}
A ray point lies on the wall of a coaxial cylinder of radius $R$ when its
distance from the cylinder axis equals $R$. Decomposing positions into
axial components along $\hat{\mathbf{a}} = \hat{y}$ and radial complements yields the
quadratic $At^2 + Bt + C = 0$ with
\begin{align}
    A &= \norm{\mathbf{v}}^2 - v_\text{axial}^2, \label{eq:A} \\
    B &= 2\bigl(\mathbf{S}_\text{oc}\cdot\mathbf{v} - S_\text{axial}\,v_\text{axial}\bigr), \label{eq:B} \\
    C &= S_\text{radial}^2 - R^2. \label{eq:C}
\end{align}
The cylinder wall crossings are $t_\text{cyl}^{\pm} = (-B \pm \sqrt{B^2-4AC})/(2A)$
when the discriminant $\Delta = B^2 - 4AC > 0$.

\emph{Cap plane intersection:}
The finite cylinder is terminated by flat caps, shared by all shells, at axial heights
$\pm H/2$ along $\hat{\mathbf{a}}$ (the dashed planes in Figure~\ref{fig:geometry}(b)).
These give two additional $t$-values
$t_{z_{1,2}} = (\pm H/2 - S_\text{axial})/v_\text{axial}$,
bounding the valid ray interval to $[t_{z,\min}, t_{z,\max}]$.

\emph{Chord length and areal density:}
Clamping the intersection interval to the ray domain $[0,1]$ gives
\begin{equation}
    t_\text{enter} = \max\!\bigl(t_\text{cyl}^-,\;t_{z,\min},\;0\bigr),
    \qquad
    t_\text{exit}  = \min\!\bigl(t_\text{cyl}^+,\;t_{z,\max},\;1\bigr).
\end{equation}
The chord length through a cylinder of radius $R$ is
\begin{equation}\label{eq:chord}
    L(R;\,i,j) =
    \begin{cases}
        (t_\text{exit} - t_\text{enter})\,\norm{\mathbf{v}}
            & \text{if } \Delta > 0 \text{ and } t_\text{exit} > t_\text{enter}, \\
        0 & \text{otherwise.}
    \end{cases}
\end{equation}
By the onion-peeling principle~\cite{SchwierzIosefzon2002}, the chord through shell $m$ is
$L(r_{m+1}) - L(r_m)$, and the areal density is
\begin{equation}\label{eq:rho}
    \rho_m(i,j) = d_m\,\bigl[L(r_{m+1};\,i,j) - L(r_m;\,i,j)\bigr], \qquad \text{ for $m$-th material },
\end{equation}
where $d_m$ is the mass density of material $m$, fixed at its nominal value
($0.95$~g/cm$^3$ for polyethylene and $8.0$~g/cm$^3$ for SS-316).
The complete output of the geometry map is
\begin{equation}
    \vv{\rho} = \mathcal{G}(\vv{\theta}) = [\rho_m(i,j)] \in \R^{N_\text{mat} \times N_\text{px}}, \text{ for }
   m=\overline{1, N_\text{mat}}, \; i=\overline{1, N_\text{h}}, \; j=\overline{1, N_\text{w}}
\end{equation}
with $N_\text{mat} = 2$ materials (poly and SS-316) and $N_\text{px} = 120^2$ pixels for the highest resolution images.

The map $\mathcal{G}$ is deterministic and admits an analytic
vector-Jacobian product with respect to $\vv{\theta}$, so gradient
information is available at the cost of a single forward pass regardless
of image resolution.

\subsection{Radiographic Model}\label{ssec:meas}

Given the areal densities $\vv{\rho} = \mathcal{G}(\vv{\theta})$, the radiographic
 model $\mathcal{M}$ predicts the log-attenuation image observed
by the detector. The prediction follows four sequential steps that
mirror the physical measurement process.

\begin{itemize}
\item \emph{Step 1: Polychromatic Beer--Lambert transmission.}
For a polychromatic bremsstrahlung source, the noiseless transmission
fraction at pixel $(i,j)$ for inspection $k$ is
\begin{equation}\label{eq:trans}
    d_k^{\rm att}(i,j)
    = \frac{\displaystyle\sum_E \phi_{0,k}(E)\,
            \exp\!\Bigl[-\sum_m \mu_m(E)\,\rho_m(i,j)\Bigr]}{%
            \displaystyle\sum_E \phi_{0,k}(E)},
\end{equation}
where $\phi_{0,k}(E)$ is the unattenuated source energy spectrum
(measured with a LaBr$_3$ scintillator
~\cite{gilbert2025}),
and $\mu_m(E)$ is the mass attenuation coefficient of material $m$ at
energy $E$ from the ENDF/B-VIII.0 library~\cite{romano2015}.
In practice, Eq.~\eqref{eq:trans} is evaluated via precomputed
look-up tables in $\vv{\rho}$, enabling fast repeated evaluations
during optimization.

\item \emph{Step 2: Scatter correction.}
Scattered radiation increases the apparent transmission.
The scatter contribution $d_k^{\rm scat}(i,j)$ is estimated from
radiographs of known material slabs~\cite{campbell2025} and
pre-removed from the data as a preprocessing step. The forward model keeps an
additive term,
\begin{equation}\label{eq:scatter}
    d_k(i,j) = d_k^{\rm att}(i,j) + d_k^{\rm scat}(i,j),
\end{equation}
where $d_k^{\rm scat}(i,j)$ captures scatter that is not fully removed. For the
purposes of this study, $d_k^{\rm scat}=0$.

\item \emph{Step 3: Blur convolution.}
The detector point-spread function (PSF) blurs the image.
The blur acts on the \emph{transmission deficit} $d_k - 1$
(the signal relative to a fully transparent beam):
\begin{equation}\label{eq:blur}
    d_k^{\rm blr}(i,j)
    = \bigl[C_k \star (d_k - 1)\bigr](i,j) + 1,
\end{equation}
implemented as the separable convolution
$d_k^{\rm blr} = C_{k}\,(d_k - 1)\,C_{k}^\top + 1$.
Each $C_k$ is a weighted mixture of Gaussian filters:
$C_k = \sum_\ell w_{k,\ell}\,G(\sigma_{k,\ell})$,
with $\sum_\ell w_{k,\ell} = 1$, calibrated from flat-field slab measurements.

\item \emph{Step 4: Flat-field correction and log-attenuation.}
Dividing by the open-beam response removes pixel-to-pixel gain
variation and beam inhomogeneity.
The predicted observable is
\begin{equation}\label{eq:logd}
    \bigl[\mathcal{M}(\vv{\rho})\bigr]_k(i,j)
    = -\log d_k^{\rm blr}(i,j),
\end{equation}
which mimics the experimentally measured log-attenuation
$-\log(I_k / I_{0,k})$.
\end{itemize}

The full data vector stacks all inspections and pixels:
\begin{equation}\label{eq:dvec}
    \mathbf{d} = \mathcal{M}(\vv{\rho}) = [-\log d_k^{\rm blr}(i,j)]
    \in \R^{N_\text{insp} \times N_\text{px}}, \text{ for }
   k=\overline{1, N_\text{insp}}, \; i=\overline{1, N_\text{h}}, \; j=\overline{1, N_\text{w}}
\end{equation}
with $N_\text{insp} = 1, 2, 3$ inspections (a combination of the three available inspections 
listed in Table~\ref{tab:modalities}), 
and $N_\text{px} = 120^2$ pixels for the highest resolution images.

\subsection{Numerical Reparameterization}\label{ssec:numrepar}

Four of the six parameters must be non-negative: $r_0, \Delta_1, \Delta_2, H \geq 0$.
A gradient-based optimizer could enforce these constraints directly as box bounds.
Posterior sampling, however, is more convenient in an unconstrained parameter
space. We therefore introduce the reparameterization $\vv{\xi} \in \R^6$ via the
Softplus map $v = S_{+}(u) = \ln(1 + e^{u})$, which enforces positivity on the
first four geometric parameters. We employ it for both the optimization and the
sampling.
The center offsets $c_y, c_z$ are left as identity maps since they are
already unrestricted. The overall numerical reparameterization is therefore written as
\begin{equation}\label{eq:reparam}
    [r_0,\;\Delta_1,\;\Delta_2,\;H,\;c_y,\;c_z] = \vv{\theta} = {\cal S}(\vv{\xi})
    = \bigl[S_{+}(\xi_1), S_{+}(\xi_2), S_{+}(\xi_3), S_{+}(\xi_4), \xi_5, \xi_6\bigr].
\end{equation}

\section{Radiographic Inference}\label{sec:inf}

\begin{figure}[h!]
\centering
\includegraphics[width=\textwidth]{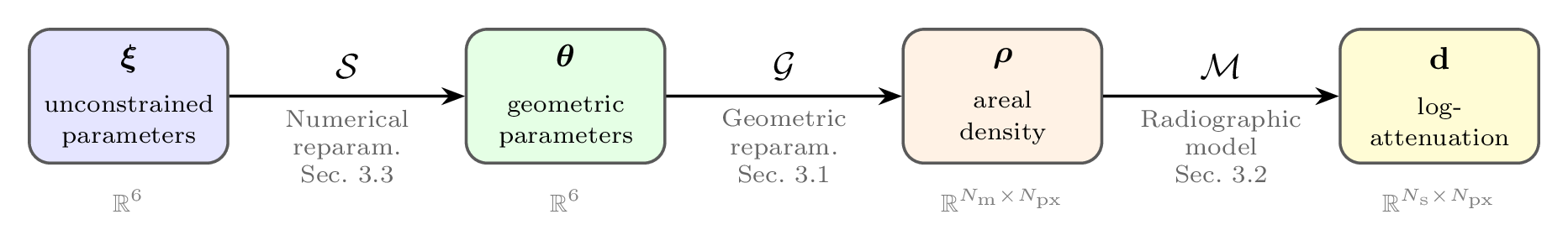}
\caption{Forward model chain from unconstrained parameters $\vv{\xi}$ to
log-attenuation data $\mathbf{d}$.
\textbf{$\mathcal{S}$}: Softplus reparameterization
$\R^6\!\to\!\R^6$ enforcing non-negativity (Sec.~\ref{ssec:numrepar}).
\textbf{$\mathcal{G}$}: ray-tracing geometry map from shape parameters to
per-pixel areal densities $\R^6\!\to\!\R^{N_{\rm m}\times N_{\rm px}}$
(Sec.~\ref{ssec:geom}).
\textbf{$\mathcal{M}$}: radiographic model from areal densities to log-attenuation $\R^{N_{\rm m}\times N_{\rm px}}\!\to\!\R^{N_{\rm s}\times N_{\rm px}}$
(Sec.~\ref{ssec:meas}).
Here $N_{\rm m}{=}2$ materials, $N_{\rm s}{=}1, 2, \text{or }3$ inspections, $N_{\rm px}{=}30^2, 60^2, \text{ or }120^2$ pixels.}
\label{fig:pipeline}
\end{figure}

Augmenting the physical model with the geometric and numerical reparameterizations, 
the complete forward model from unconstrained parameters to observed data is shown in Figure~\ref{fig:pipeline}.
We write $\mathcal{F} = \mathcal{M} \circ \mathcal{G} \circ \mathcal{S}$ for the
full composed map. Each step is differentiable, so the analytic vector-Jacobian
product $J^\top\mathbf{u}$, with $J = \partial\mathcal{F}/\partial\vv{\xi}$, is
available via the chain rule through $\mathcal{M}$, $\mathcal{G}$ and
$\mathcal{S}$.

The inverse problem is to recover $\vv{\xi}$ from the observed data
$\mathbf{d}$. Pushing the estimate through the forward model then gives the
corresponding geometric parameters, the areal densities and, for validation,
the predicted measurements.

\subsection{Deterministic Optimization}

Conventionally the inverse problem is solved by a deterministic optimization that
yields a single point estimate $\hat{\vv{\xi}}$ of the parameters by minimizing
the weighted misfit over the unconstrained parameter space:
\begin{equation}\label{eq:obj}
    \hat{\vv{\xi}}
    = \arg\min_{\vv{\xi} \in \R^6}\;
      \ell(\vv{\xi}),
    \qquad
    \ell(\vv{\xi})
    = \frac{1}{2}
      \norm{\Sigma^{-1/2}\bigl(\mathbf{d} - \mathcal{F}(\vv{\xi})\bigr)}^2,
\end{equation}
where $\Sigma = \mathrm{diag}(\vv{\sigma}^{2})$. Note that the measurement noise sizes encoded in the 
vector $\vv{\sigma}$ are relevant for weighting the residuals in the objective function, but their scale is 
irrelevant for the resulting optimal parameters. In other words, multiplying $\vv{\sigma}$ 
by a constant factor does not change the location of the optimum $\hat{\vv{\xi}}$. 

The objective is minimized by the limited-memory BFGS algorithm with box
constraints (L-BFGS-B)~\cite{byrd1995, zhu1997} using the analytic gradient
$\nabla_{\vv{\xi}}\ell = J^\top(\Sigma^{-1}(\mathcal{F}(\vv{\xi})-\mathbf{d}))$, 
where $J=\partial\mathcal{F}/\partial\vv{\xi}$ is the Jacobian of the forward 
model with respect to the unconstrained parameters.
The gradient is computed via the chain rule through gradients of $\mathcal{M}$, $\mathcal{G}$, and $\mathcal{S}$.
To mitigate sensitivity to the starting point, the optimizer is restarted
from several independent random initial points, and the run with the lowest
objective value is retained. The geometric parameters are recovered as $\hat{\vv{\theta}} = \mathcal{S}(\hat{\vv{\xi}})$.
Non-negativity of $r_0, \Delta_1, \Delta_2, H$ is thus guaranteed implicitly by the definition of 
$\mathcal{S}$ described in Section~\ref{ssec:numrepar}.

Gilbert et al.~\cite{gilbert2025} solve an analogous least-squares problem over the
full pixel-density field $\vv{\rho}$ ($28{,}800$ unknowns for a $120\times120$
image with two materials) with optional total-variation regularization to help stabilize
the solution. The present geometric parameterization sidesteps this
regularization. Encoding the annular object in six parameters makes the
inverse problem well-regularized without additional penalty terms.

The same reduction, from $28{,}800$ unknowns to six, is what brings the
posterior within reach. The cost of random-walk MCMC
grows with dimension \cite{roberts1997} and the adaptive scheme used
here compounds the difficulty, since it estimates a dense $d \times d$ proposal
covariance from the chain's own history \cite{haario2001}. At $d = 6$ that
covariance has $21$ distinct entries, and the $10^5$-step chains of
Section~\ref{sec:bayes} run in minutes. Over the full field it would have more
than $4 \times 10^{8}$ entries, which no chain of feasible length can estimate.
Total-variation regularization makes the field problem well-posed enough to
\emph{optimize}, but it does not make it feasible to sample. Dimension reduction
is therefore a necessary step that allows one to
convert a point estimate into a posterior in a computationally tractable manner.

\subsection{Bayesian Inference}\label{sec:bayes}

The deterministic estimate $\hat{\vv{\theta}}$ yields no confidence metrics.
Radiographic inversion is fundamentally ill-posed, as multiple parameter
combinations can produce indistinguishable projections. Measurement noise compounds
this non-uniqueness, and forward model approximations (discretization,
energy-spectrum model, PSF calibration, etc.) introduce errors that a point
estimate cannot propagate to derived quantities (such as shell thicknesses).
CRLB analysis bounds the variance of any unbiased
estimator but assumes approximate linearity near the truth and yields only a
bound, not the full uncertainty shape. In the nonlinear, potentially
non-Gaussian regime it can substantially underestimate the actual uncertainty.
What is needed is a full joint posterior distribution, from which credible
intervals, parameter correlations, and concrete risk statements 
(\emph{e.g.}, the probability a shell thickness falls below a safety threshold) follow.

Bayesian inference provides a mathematically rigorous and 
consistent framework for this task~\cite{stuart2010, gelman2013, tarantola2005}.
It treats the unknown parameters as random variables and updates an
initial \emph{prior} distribution with the information in the data to
obtain the \emph{posterior} distribution, which is the complete
probabilistic answer to the inverse problem. Bayes' theorem combines the likelihood of the observed data with prior
knowledge to produce the posterior distribution over parameters:
\begin{equation}\label{eq:bayes}
    \underbrace{\pi(\vv{\xi}\given\mathbf{d})}_{\text{posterior}}
    =
    \frac{%
      \overbrace{\pi(\mathbf{d}\given\vv{\xi})}^{\text{likelihood}}
      \;\cdot\;
      \overbrace{\pi(\vv{\xi})}^{\text{prior}}
    }{%
      \underbrace{\pi(\mathbf{d})}_{\text{evidence}}
    }.
\end{equation}
The \emph{prior} encodes knowledge about the parameters before the data
is collected. Physical constraints are already satisfied by construction.
The map $\mathcal{S}$ keeps $r_0$, $\Delta_1$, $\Delta_2$ and $H$ non-negative
(Section~\ref{ssec:numrepar}), and the cumulative sum~\eqref{eq:radii} inside
$\mathcal{G}$ turns this into the ordering $r_0 \leq r_1 \leq r_2$.
A flat prior on
$\vv{\xi}$ is not uninformative about the geometric parameters. Through the
Softplus map it implies a non-uniform prior on $\vv{\theta}$, with density
proportional to $1/(1-e^{-\theta_k})$ for the four non-negative parameters,
which concentrates mass near zero. This matters along the $(r_0,\Delta_1)$
ridge, where the posterior largely follows the prior
(Section~\ref{ssec:ridge}). We instead take a uniform prior on $\vv{\theta}$
and use the corresponding transported prior on $\vv{\xi}$
(Section~\ref{ssec:priorrepar}).
The \emph{likelihood} scores every candidate parameter vector $\vv{\xi}$ by
how probable the observed data $\mathbf{d}$ would be if the physics
were exactly described by $\mathcal{F}(\vv{\xi})$. It is the formal
quantification of data fit, weighted by measurement uncertainty. 
A high likelihood means the forward model at $\vv{\xi}$ reproduces
the radiographic images closely. 
The \emph{posterior}, a probability distribution over all parameter vectors
conditioned on the observed data, is the complete answer to the inverse
problem. Point summaries such as the posterior mean or the maximum a posteriori
(MAP) estimate are derived from it. The full distribution also yields credible
intervals, marginal densities, and push-forward uncertainty bands in parameter
or physical space, none of which are available from deterministic inversion
alone.
The \emph{evidence} $\pi(\mathbf{d}) = \int \pi(\mathbf{d}\given\vv{\xi})\,\pi(\vv{\xi})\,\mathrm{d}\vv{\xi}$
is a normalizing constant. For parameter inference with a fixed model it can be
dropped, and the posterior is characterized only up to proportionality.

\subsubsection{Prior specification and likelihood selection}
\label{ssec:priorrepar}

Expert knowledge about this object concerns geometric parameters $\vv{\theta}$ (radii, shell
thicknesses and a height, in cm) and not $\vv{\xi}$, which is introduced 
only to make the parameter space unconstrained. We therefore state the prior on
$\vv{\theta}$ and transport it to $\vv{\xi}$, rather than placing it directly on
$\vv{\xi}$. A density that is flat in one of these coordinates is not flat in
the other, so this choice needs to be made explicitly.

We take $\pi_{\vv{\theta}}$ uniform on the physical box
$\mathcal{B} = [0,10] \times [0,5] \times [0,5] \times [0,20] \times [-5,5]^2$~cm,
wide enough to be uninformative on the scale of the object while excluding
unphysical geometries. Let $\sigma(\xi)=1/(1+e^{-\xi})$ denote the logistic
sigmoid. Since $\mathrm{d}\theta_k/\mathrm{d}\xi_k = \sigma(\xi_k)$ for each of
the $n_s = 4$ Softplus components, the change of variables gives
\begin{equation}\label{eq:priorxi}
    \log \pi_{\vv{\xi}}(\vv{\xi})
    = \sum_{k=1}^{n_s} \log \sigma(\xi_k) + \text{const}
    = -\sum_{k=1}^{n_s} S_{+}(-\xi_k) + \text{const},
    \qquad \mathcal{S}(\vv{\xi}) \in \mathcal{B},
\end{equation}
so the Softplus function that defines the reparameterization also provides the
correction, with both the term and its gradient available in closed form.

Because $\pi_{\vv{\xi}}$ is not constant, the deterministic objective~\eqref{eq:obj} is augmented with the matching $-\sum_k \log\sigma(\xi_k)$ term as a regularization, 
and the deterministic optimum and the mode of the sampled posterior remain consistent.

One of the advantages of Bayesian inference is that it explicitly allows for 
the probabilistic assumptions of model/data mismatch 
to be stated and scrutinized. In the present case, we assume that the measurement noise is independent 
and Gaussian with known variances $\vv{\sigma}^2$.
This is a common assumption in inverse problems, and is justified by the central limit theorem when the noise arises 
from the sum of many independent sources. Under this assumption, the likelihood function of the unconstrained parameters is
\begin{equation}\label{eq:lik}
    L(\vv{\xi}) = \pi(\mathbf{d}\given\vv{\xi})
    = \prod_{i=1}^{N_\text{insp} \times N_\text{px}} \frac{1}{\sqrt{2\pi}\sigma_i}\,
      \exp\!\biggl(-\frac{(d_i - \mathcal{F}(\vv{\xi})_i)^2}{2\sigma_i^2}\biggr)
    \propto
    \exp\!\bigl(-\ell(\vv{\xi})\bigr),
\end{equation}
where the negative log-likelihood 
$\ell(\vv{\xi}) = \tfrac{1}{2}\norm{\Sigma^{-1/2}(\mathbf{d}-\mathcal{F}(\vv{\xi}))}^2$ 
is exactly defined as in the deterministic 
case~\eqref{eq:obj}, up to an additive constant that does not depend on $\vv{\xi}$.
Combining this with the transported prior~\eqref{eq:priorxi} and dropping the
evidence, which is irrelevant for parameter inference, the posterior becomes
\begin{equation}\label{eq:post}
    \pi(\vv{\xi}\given\mathbf{d})
    \propto \exp\!\bigl(-\ell(\vv{\xi})\bigr)\,\prod_{k=1}^{n_s}\sigma(\xi_k)
    = \exp\!\Bigl(-\ell(\vv{\xi}) - \sum_{k=1}^{n_s}S_{+}(-\xi_k)\Bigr),
    \qquad \mathcal{S}(\vv{\xi}) \in \mathcal{B}.
\end{equation}

Maximizing the posterior is equivalent to minimizing
$\ell(\vv{\xi}) + \sum_k S_{+}(-\xi_k)$, so the regularized deterministic optimization
solution is also the MAP estimate of the posterior. 
However, the posterior contains much more information than the MAP point
estimate, as it quantifies the full uncertainty in the parameters.

\subsubsection{Choice of the residual weighting}\label{ssec:weighting}

The deterministic objective~\eqref{eq:obj} and the negative log-likelihood
in~\eqref{eq:lik} are the same expression, so $\Sigma$ is chosen once and
governs both stages. It is the only place in the pipeline where a judgement
about the residuals enters, and in this case it is not a measured property of the
instrument. Background pixels carry no geometric information, since the forward model predicts
zero attenuation there for every admissible geometry. Yet those pixels are the
majority, and under uniform weighting they dominate the misfit by sheer
count. We therefore down-weight them by letting $\sigma$ decrease linearly with
the signal $|d_k|$,
\begin{equation}\label{eq:sigma}
    \sigma_k(i,j)
    = a + b\left(1 - \min\!\left(\frac{|d_k(i,j)|}{d_{\rm ref}},\, 1\right)\right),
\end{equation}
where $d_{\rm ref}$ is the $0.999$ quantile of $|\mathbf{d}|$ pooled over
inspections. Thus $\sigma = a$ at the attenuation peak and $\sigma = a + b$ in
the background. The ratio of statistical weights $\sigma^{-2}$ between the two
extremes is $\bigl((a+b)/a\bigr)^2$, governed by $b/a$ alone. We use
$a = 0.1$ and $b = 5.0$ for the weighted likelihood, a ratio of $2601$.
The unweighted likelihood uses a uniform $\sigma = 1$ ($a = 1$, $b = 0$).
Instead of a formal
optimization, we chose this setting empirically on the two X-ray inspections at
$120\times120$, among weight ratios from $9$ to $10{,}201$. A later check with
$a = 0.05$ and $0.02$ at the same $b$ (ratios up to $63{,}001$), over all
configurations, gave no consistent improvement and made the deterministic
problem harder to optimize.

The weighting is a modeling decision
taken before any inference. From a single optimum it is hard to judge its impact. The Bayesian treatment makes it
assessable. Two settings can place their minimizers close together and still imply
quite different posteriors. Besides, the deterministic problem itself becomes
harder to solve as the weighting sharpens, as described in Section~\ref{ssec:det_hard}. With the
posterior in hand one can see which parameter combinations the weighting has
moved, by how much, and whether it has pushed the answer against a prior bound.

The appropriate choice is problem dependent, since $a$ and $b$
encode an assumed contrast between object and background.
Section~\ref{ssec:weighting_res} compares the weighted and unweighted likelihoods on the present object, while the polyethylene object study in Section~\ref{ssec:poly} is a case for which the unweighted likelihood outperforms the weighted ones.

\subsubsection{Markov chain Monte Carlo}

The posterior~\eqref{eq:post} does not admit a closed-form expression
because the forward model $\mathcal{F}$ includes a composition of a nonlinear reparameterization, a
ray-tracing map and an attenuation model.
We employ MCMC to sample from the posterior distribution. 
It makes no assumption about the shape of the posterior and requires only the ability to evaluate 
$\pi(\mathbf{d}\given\vv{\xi})\pi(\vv{\xi})$ pointwise, 
which reduces to a single forward-model evaluation per proposed sample. 

Within MCMC, the Metropolis--Hastings algorithm accepts or rejects each
proposed sample using the acceptance ratio
$\alpha = \min\!\bigl(1,\;\pi(\vv{\xi}^*\given\mathbf{d})/
                         \pi(\vv{\xi}^{(t)}\given\mathbf{d})\bigr)$,
where $\vv{\xi}^*$ denotes the proposed state and $\vv{\xi}^{(t)}$ the current state.
A key practical difficulty is tuning the proposal covariance. The Adaptive MCMC (AMCMC) tackles this by continuously updating the proposal covariance from the
history of the chain~\cite{haario2001}. We use the AMCMC implementation in the
PyTUQ library~\cite{pytuq2025}.
The chain is initialized at the current deterministic estimate $\hat{\vv{\xi}}$, which
provides a warm start in the high-probability region of the posterior.
Section~\ref{ssec:det_hard} describes how this estimate is itself improved with
the help of earlier chains.

We typically use $N=10^5$ MCMC steps. The first half of the chain (burn-in) is
discarded and every 10th remaining sample is retained, yielding $\sim\!5000$
approximately decorrelated posterior samples $\{\vv{\xi}^{(k)}\}_{k=1}^{K}$
that form the basis of uncertainty summaries.

\subsubsection{Posterior Push-Forward Uncertainty}

The retained samples $\{\vv{\xi}^{(k)}\}_{k=1}^K$ encode the full joint
posterior and support uncertainty summaries at three levels of the forward
pipeline in Figure~\ref{fig:pipeline}.

\emph{Geometric parameters:}
The posterior over $\vv{\theta}^{(k)} = \mathcal{S}(\vv{\xi}^{(k)})$ describes
uncertainty in the six shape parameters directly.
Marginal densities $\pi(\theta_i \given \mathbf{d})$ are estimated from
the empirical histogram of the retained chain, and $90\%$
credible intervals follow from the 5th and 95th empirical quantiles.
Joint two-dimensional marginals $\pi(\theta_i, \theta_j \given \mathbf{d})$
reveal parameter correlations. For instance, the air-core radius $r_0$
and the poly-shell thickness $\Delta_1$ are negatively correlated, because the
data constrains their sum $r_1 = r_0 + \Delta_1$ more tightly than each
individually.

\emph{Areal-density fields:}
Propagating samples through the geometry map gives push-forward density
fields $\vv{\rho}^{(k)} = (\mathcal{G}\circ \mathcal{S})(\vv{\xi}^{(k)}) = \mathcal{G}(\vv{\theta}^{(k)}) \in
\R^{N_\text{mat} \times N_\text{px}}$, perhaps the most important quantity of interest for this material quantification problem.
For each pixel $(i,j)$ and material $m$, the empirical distribution of
$\rho_m^{(k)}(i,j)$ yields a per-pixel credible interval on the
reconstructed areal density, and the sample mean provides a point estimate that accounts for all posterior mass.

\emph{Predicted data:}
The posterior push-forward
$\mathbf{d}^{(k)} = \mathcal{F}(\vv{\xi}^{(k)}) = (\mathcal{M}\circ\mathcal{G}\circ \mathcal{S})(\vv{\xi}^{(k)}) = = \mathcal{M}(\vv{\rho}^{(k)})$
propagates parameter uncertainty all the way to data space.
Comparing the spread of $\{\mathbf{d}^{(k)}\}$ against the observed log-attenuation data provides a visual posterior predictive check. Push-forward bands
concentrated around the data indicate an adequate model, while systematic
deviations indicate model misspecification.

\section{Results}\label{sec:results}

Each annulus has
nominal dimensions (Section~\ref{sec:data}), and those values are reported alongside the posteriors
throughout as a \emph{reference}, not necessarily an inference quality check. 
The forward model of Section~\ref{sec:fwd} is a deliberate simplification including uniform shells, an
idealized source spectrum, and a scatter and blur correction fitted to calibration
data. Besides, the object as measured is not the object as modeled. It rests on a
pedestal that the neutron probe registers and the model does not represent.
Furthermore, the annular objects are actually constructed block-wise rather than as a single object. A bigger variation from the assumed annular geometry is that the objects scanned have holes along the annulus from top to bottom to mount the assembly to a plate, as shown in Figure~\ref{fig:setup}. For the measurements here, these were left empty. These imperfections were left in place, as a realistic case of a geometric model that does not fully represent the object.
Either way, when the posterior sits away from a nominal value, the useful
question is what the discrepancy reveals about the model and the measurement.
Whether the method recovered the nominal value matters less. 
Note that a point estimate often cannot raise that question at all. A posterior
can, and much of what follows is an attempt to do so.

\subsection{Demonstration: two X-ray inspections at $120\times120$}
\label{ssec:demo}

We begin with the highest-resolution configuration available, namely the
4~MVp and 7.5~MVp inspections together at their nominal $120\times120$ image
size. We use the weighted likelihood of Section~\ref{ssec:weighting} and the
uniform-$\vv{\theta}$ prior of Section~\ref{ssec:priorrepar}. The chain is run
five times from independent seeds, with $10^5$ AMCMC samples each and the first
half discarded as burn-in.
The MCMC traces (Figure~\ref{fig:demo_trace}) are stationary over the
retained samples.

\begin{figure}[h!]
\centering
\includegraphics[width=0.6\textwidth]{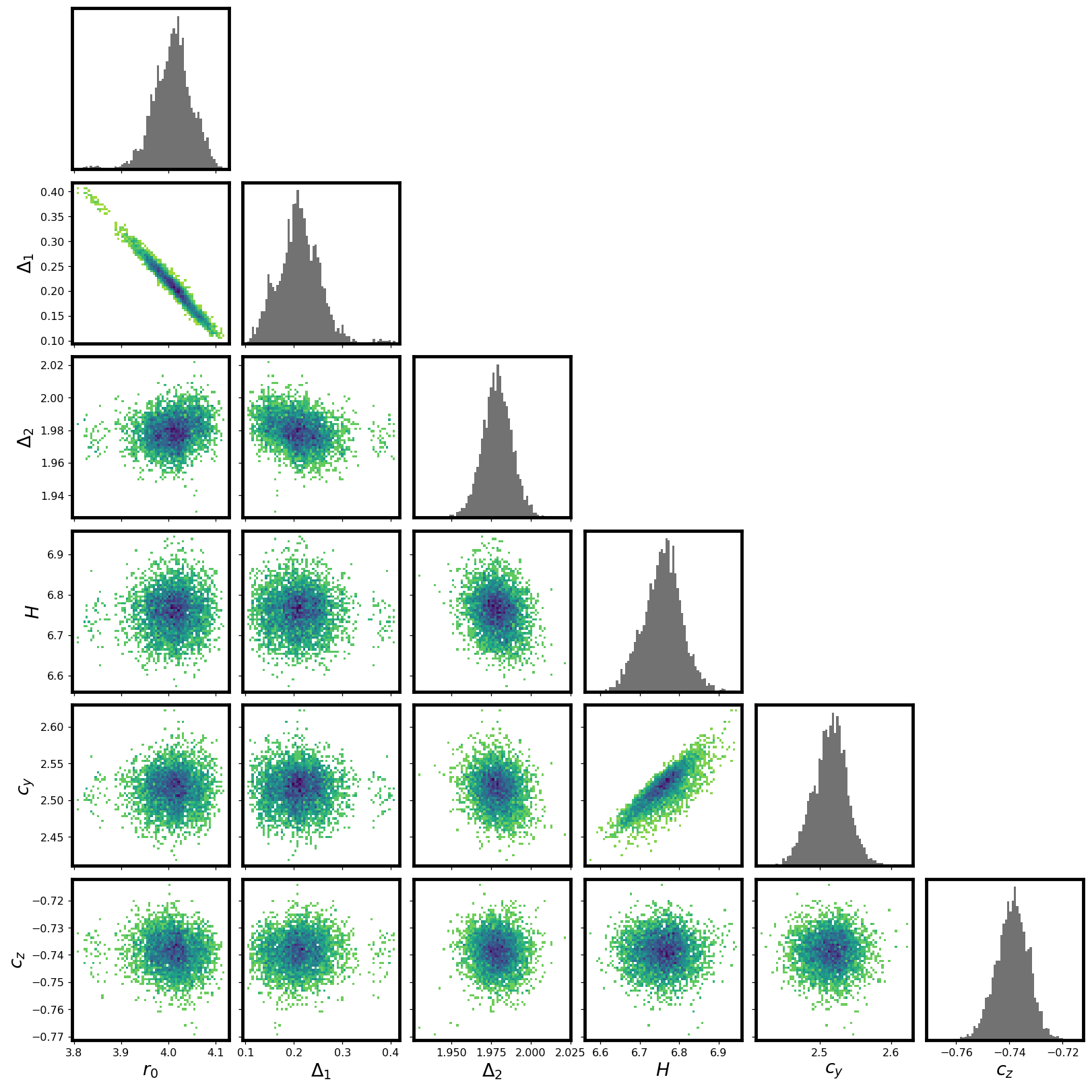}
\caption{Joint posterior over the six geometric parameters, for the two X-ray inspection case, drawn as 2-D histograms with empty bins left white. All $5001$ post-burn-in
samples are accounted for. Nominal values lie outside the plotted range for every parameter at this resolution and are not shown. They are listed in Table~\ref{tab:demo}.}
\label{fig:demo_tri}
\end{figure}

The joint posterior is demonstrated in Figure~\ref{fig:demo_tri}, and it highlights further details that 
a point estimate would not have shown. The dominant structure is the
tight anti-correlated band in $(r_0,\Delta_1)$, at a correlation of $-0.98$.
The second is a strong positive coupling between the cylinder height $H$ and
the vertical offset $c_y$, at $+0.81$. Two X-ray views taken through nearly the
same axis cannot separate a taller cylinder from one displaced along that axis.
These are properties of the viewing geometry that a deterministic inversion would not have revealed.

\begin{figure}[h!]
\centering
\includegraphics[width=0.66\textwidth]{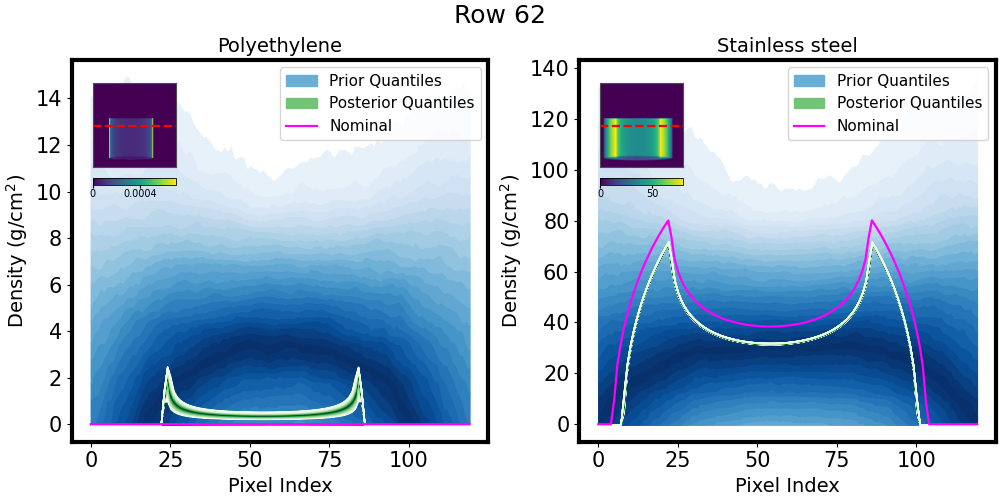}
\caption{Prior and posterior areal density along row 62, for the two X-ray inspection case, for polyethylene (left) and SS-316 (right). Note that nominally the object contains no polyethylene. The contraction from the blue band to the green one is effectively the information the two radiographs supply. Inset: the nominal areal density field for that material, with the plotted row marked in dashed red line.}
\label{fig:demo_priorpost}
\end{figure}

Figure~\ref{fig:demo_priorpost} demonstrates the prior-to-posterior transition 
in the space of interest, \emph{i.e.} for the areal density. 
The prior admits any areal density up to roughly
$15$~g/cm$^2$ of polyethylene and $140$~g/cm$^2$ of SS-316 along this selected row. The posterior confines the first below $2.5$ and pins the second to a narrow envelope tracking the shell walls. Quantifying the `learning' further, the posterior standard deviation is smaller than the prior's by a factor of $154$ for
$\Delta_2$, $121$ for $H$ and $372$ for $r_1 = r_0 + \Delta_1$. By contrast, $r_0$ and $\Delta_1$ individually contract only by factors of $52$ and $24$, respectively. 
The data is thus far more informative about the inner radius $r_1$ of the steel
shell than about how the space inside it divides between air and polyethylene.
This is the same $(r_0,\Delta_1)$ degeneracy challenge, now visible simply by analyzing the prior-to-posterior shrinkage as a metric of `learnability'.

\begin{figure}[h!]
\centering
\begin{minipage}{0.49\textwidth}
\centering
\includegraphics[width=\textwidth]{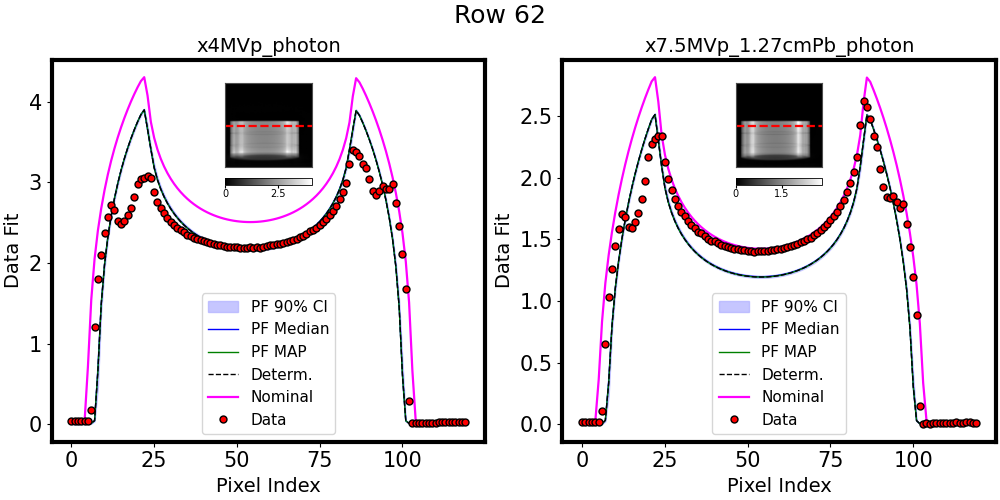}\\
\small (a)
\end{minipage}\hfill
\begin{minipage}{0.49\textwidth}
\centering
\includegraphics[width=\textwidth]{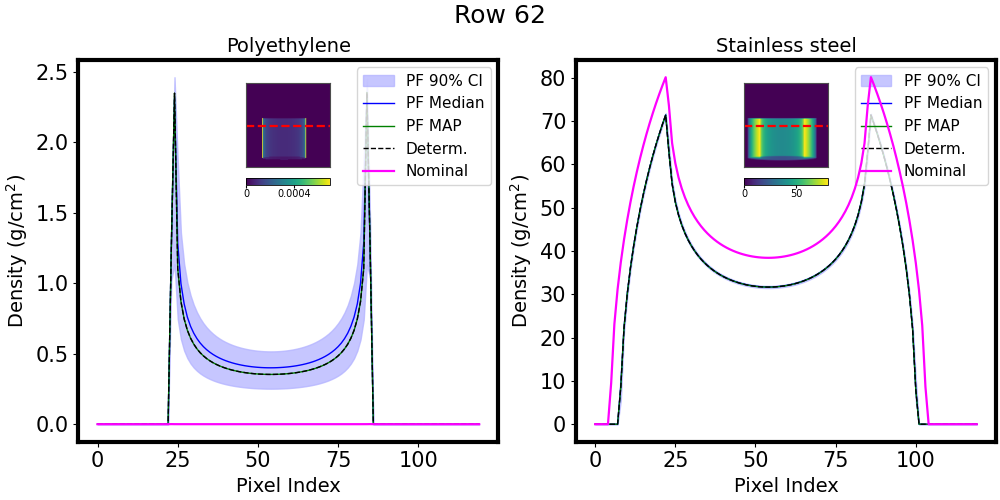}\\
\small (b)
\end{minipage}
\caption{Demonstration for the two X-ray inspection case at $120\times120$,
along detector row 62. (a) Posterior predictive log-attenuation for the 4~MVp
(left) and 7.5~MVp (right) inspections. The deterministic estimate and the MAP
lie under the median and are not separately visible. (b) The same posterior
pushed forward to areal density for polyethylene (left) and SS-316 (right),
with the $90\%$ credible band. Note that nominally the object contains no
polyethylene. Insets: the radiograph in (a) and the nominal areal density field
in (b), with the plotted row marked in dashed red.}
\label{fig:demo_shade}
\end{figure}

Figure~\ref{fig:demo_shade}(a) shows the posterior samples pushed forward through
the forward model to the log-attenuation along one row, compared with the
measurement. The fit tracks the data closely, and the credible band is too
narrow to resolve at this scale. The visible separation on the shell peaks is
between the prediction and the \emph{nominal} object, not between the
prediction and the data.
It is also evident here that the presence of the holes in the experimental object is driving some of the misfit between the data and the nominal line profile.

Figure~\ref{fig:demo_shade}(b) pushes the same posterior forward to the areal
density of each material, and there the uncertainty is distributed very
unevenly. At the shell peak along
row 62 the SS-316 band spans barely $1\%$ of its median, while polyethylene
retains a band of about $50\%$ of its median. That disparity is the
$(r_0,\Delta_1)$ degeneracy of Section~\ref{ssec:ridge} in physical units.
The steel dominates the attenuation and is tightly constrained, while the amount of polyethylene sitting in its shadow is not well constrained. The full density fields
(Figure~\ref{fig:demo_density}) show the same pattern across the detector, with
SS-316 uncertain only at the object's boundaries and polyethylene uncertain
over its whole footprint.

\begin{table}[h!]
\centering
\caption{Posterior summary for the two X-ray inspection case at
$120\times120$. The $5\%$ and $95\%$ quantiles bound the $90\%$ credible
interval. Lengths in cm. The centering offsets $c_y$ and $c_z$
have no specified nominal value.
}
\label{tab:demo}
\small
\begin{tabular}{lccccccc}
\toprule
 & $r_0$ & $\Delta_1$ & $\Delta_2$ & $H$ & $c_y$ & $c_z$ & $r_1 = r_0+\Delta_1$ \\
\midrule
posterior median & 4.017 & 0.204 & 1.980 & 6.760 & 2.516 & $-$0.739 & 4.219 \\
posterior std.\ dev. & 0.056 & 0.059 & 0.009 & 0.048 & 0.024 & 0.006 & 0.009 \\
$5\%$ quantile  & 3.934 & 0.082 & 1.964 & 6.675 & 2.473 & $-$0.749 & 4.205 \\
$95\%$ quantile & 4.129 & 0.288 & 1.996 & 6.834 & 2.553 & $-$0.729 & 4.234 \\
\midrule
nominal & 4.200 & 0.000 & 2.400 & 7.620 & --- & --- & 4.200 \\
\bottomrule
\end{tabular}
\end{table}

Table~\ref{tab:demo} aggregates some of the results numerically. 
The identified combination
$r_1 = r_0 + \Delta_1 = 4.219$~cm is within $0.02$~cm of the nominal outer
radius. Its posterior standard deviation is $0.009$~cm, compared to about
$0.06$~cm for $r_0$ and $\Delta_1$ individually, due to the unidentifiable ridge
detailed further in Section~\ref{ssec:ridge}.
The height comes out at $6.76$ compared to a nominal $7.62$~cm and
$\Delta_2$ at $1.98$ compared to $2.40$~cm, both by margins far exceeding the
credible intervals. This is the model-versus-measurement gap we anticipated earlier due to imperfections of the model.

\subsection{Demonstration: all inspections at $30\times30$}\label{ssec:demo_neutron}

The neutron detector has a $30\times30$ resolution, 
hence here we combine all three inspections at that lower resolution. 
Moving from
Section~\ref{ssec:demo} to here changes the inspection set and the resolution
at once, so a difference between the two cannot be attributed to either alone.
Sections~\ref{ssec:weighting_res} and~\ref{ssec:insp} separate the two effects
properly, holding the inspection set fixed while resolution varies and vice versa. 

\begin{table}[h!]
\centering
\caption{Posterior summary with all three inspections at $30\times30$, in the
format of Table~\ref{tab:demo}.}
\label{tab:demo_nn}
\small
\begin{tabular}{lccccccc}
\toprule
 & $r_0$ & $\Delta_1$ & $\Delta_2$ & $H$ & $c_y$ & $c_z$ & $r_1 = r_0+\Delta_1$ \\
\midrule
posterior median & 3.718 & 0.619 & 1.933 & 7.832 & 2.680 & $-$0.840 & 4.353 \\
posterior std.\ dev. & 0.444 & 0.448 & 0.058 & 0.429 & 0.184 & 0.058 & 0.067 \\
$5\%$ quantile  & 2.805 & 0.133 & 1.844 & 7.208 & 2.417 & $-$0.905 & 4.182 \\
$95\%$ quantile & 4.187 & 1.535 & 2.032 & 8.627 & 3.016 & $-$0.695 & 4.420 \\
\midrule
nominal & 4.200 & 0.000 & 2.400 & 7.620 & --- & --- & 4.200 \\
\bottomrule
\end{tabular}
\end{table}

Most of what changes between Tables~\ref{tab:demo} and~\ref{tab:demo_nn} is
attributable to the loss of pixels. Each detector drops from $120\times120$ to
$30\times30$, a sixteen-fold reduction. Since a third inspection is added at
the same time, the total number of data points falls by a factor of
$32/3 \approx 11$. The credible interval on $r_1$ widens
from $0.03$ to $0.24$~cm, and the posterior standard deviation of $r_0$ from $0.06$ to $0.44$~cm.
The same widening carries over to the areal densities, shown together with the
posterior predictive fit in Section~\ref{sm:nn}. At the shell peak the
SS-316 band grows from $1\%$ to $17\%$ of its median and the polyethylene band
from $50\%$ to nearly $80\%$. The spatial pattern is unchanged, with SS-316
uncertain at its boundaries and polyethylene uncertain throughout.
Of the three inspections, the neutron constrains the shell interior least.
Its predictive band is the widest, and its root-mean-square error is the
largest, $0.44$ compared to $0.41$ for 4~MVp and $0.23$ for 7.5~MVp.

\begin{figure}[h!]
\centering
\includegraphics[width=0.6\textwidth]{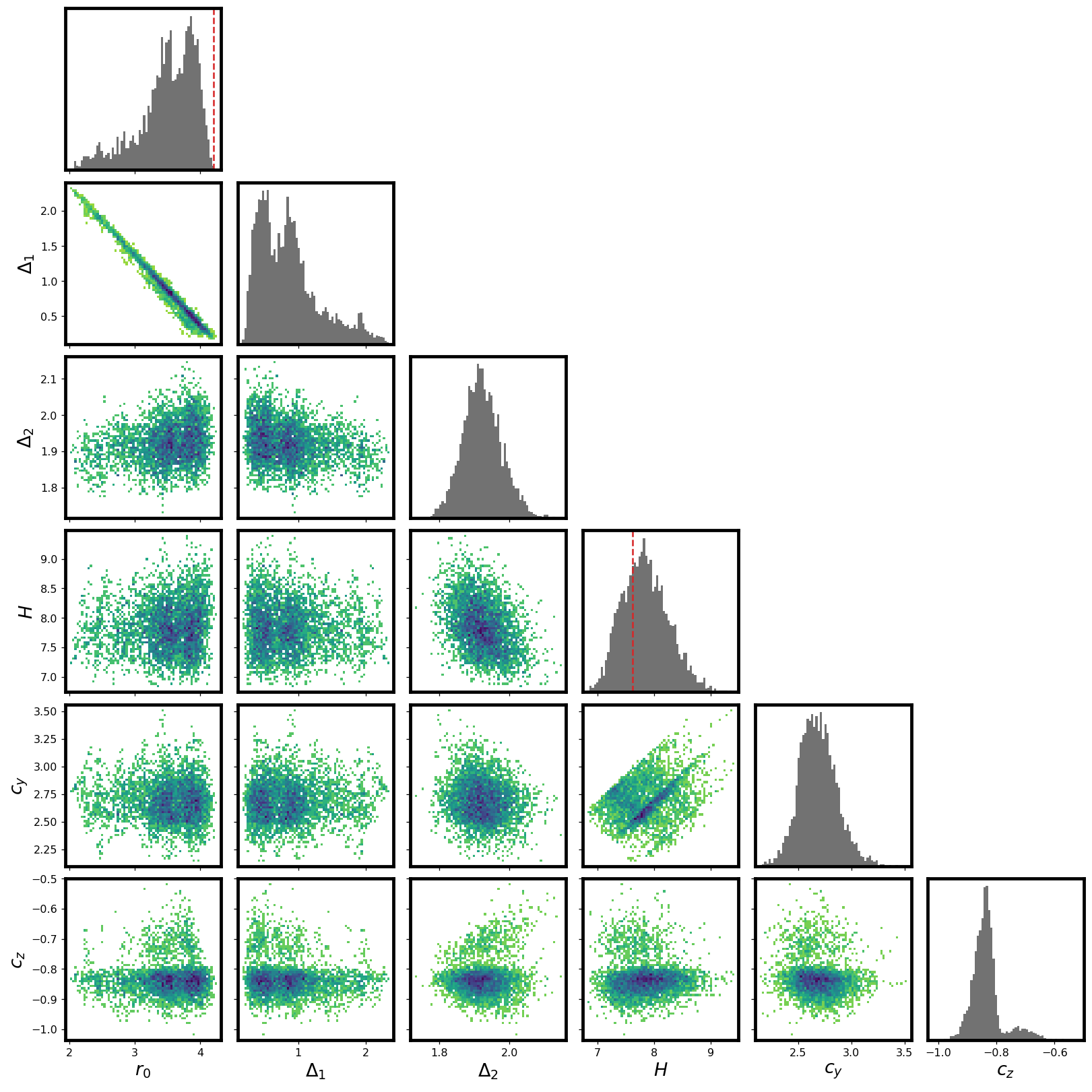}
\caption{Joint posterior with all three inspections at $30\times30$, drawn as
in Figure~\ref{fig:demo_tri}. The $(r_0,\Delta_1)$ ridge persists at $-0.99$
while the $H$--$c_y$ band has largely dispersed. The broader posterior also
exposes multimodality in $\Delta_1$ and $c_z$ that the high-resolution case
does not show.}
\label{fig:demo_nn_tri}
\end{figure}

The joint posterior is shown in Figure~\ref{fig:demo_nn_tri}. The $(r_0,\Delta_1)$
ridge is undisturbed at $-0.99$, confirming that the degeneracy is not a
resolution artifact. Two features absent from the high-resolution case appear
instead. The $\Delta_1$ and $c_z$ marginals are visibly multimodal, indicating
the sampler is exploring structure that the tighter posterior of
Section~\ref{ssec:demo} never reached. Also, a light $\Delta_2$--$H$ coupling appears. With fewer
pixels the shell thickness and the height begin to trade against one another. Further, the $H$--$c_y$ coupling that
dominated the high-resolution posterior at $+0.81$ falls to $+0.28$ here, and
the height moves from $6.76$ to $7.83$~cm while the nominal value is $7.62$. 
This does
not necessarily mean that the neutron measures the height more accurately.
Inspection subsets that include the neutron tend to return a taller cylinder, likely
because the neutron radiograph also sees the pedestal beneath the object, while
the X-ray data returns a shorter one. Combining them partly cancels the two
biases (Section~\ref{ssec:insp}). The neutron inspection 
adds little when it comes to constraining the radii.

\subsection{The deterministic solver}
\label{ssec:det_hard}

Finding the deterministic optimum turned out to be harder than one would expect
for a six-parameter problem. We solve it with L-BFGS-B and analytic gradients,
restarted from independent random points (Section~\ref{sec:inf}). The
resolution and inspection studies together comprise $16$ configurations: the
4~MVp, 7.5~MVp and paired X-ray inspections at each of the three resolutions,
and the seven inspection subsets at $30\times30$. The three X-ray subsets at
$30\times30$ appear in both studies and were solved separately in each. For
each configuration, we first ran a generous multistart of 400 restarts at
$30\times30$, 200 at $60\times60$, and 100 at $120\times120$. Even so, it did
not reach the best optimum we eventually found in $7$ of the $16$
configurations. The smaller blind multistart of $40$
restarts that each run performs before sampling did worse, missing that
optimum in $95\%$ of the eighty runs behind this study. Perhaps surprisingly,
the misses are largest in the most informative configurations, such as the two
X-ray inspections at $120\times120$, and smallest with all three inspections at
$30\times30$. More data sharpens the objective, which helps the sampler, but
more pixels likely also mean more of the small local minima described next.

The failed solves are not a matter of slow convergence. Restarting L-BFGS-B
from where they stop does not improve the objective, so they end at genuine
local minima. Some of these are due to the forward model itself. With a
pixelated detector the chord through a cylinder changes like the square root of
the distance to tangency, so the objective has a small cusp wherever a boundary
crosses a ray's tangent point. A gradient-based method stops at such a cusp,
and curvature information does not help there. Others are separate basins,
such as the all-polyethylene end of the $(r_0,\Delta_1)$ ridge, and random
restarts scatter among them rather than finding the deepest one.

What resolves this is restarting the optimizer from points the sampler has
visited. The chain moves between these minima rather than stopping in one, so
its best sample is a much better starting point than any random draw. This may
seem circular, since the chain itself is started at the deterministic estimate. In practice the two steps alternate across runs
rather than within a single run. Each run first optimizes, starting from the
blind multistart and from the best optimum found so far for its configuration,
and then starts its chain at the result. Better points found by the chain are
used as additional starting points when the optimum of that configuration is
solved again for later runs. A chain therefore never seeds its own deterministic
estimate, and the agreement between the two remains a fair comparison. With this
procedure, the deterministic optimum and the mode of the sampled posterior
coincide to numerical precision.

This inverts the usual ordering. Bayesian sampling is normally presented as
something added \emph{after} a point estimate, to put error bars on it. Here the non-gradient-based MCMC also 
helps make the point estimate trustworthy.

\subsection{Non-identifiable parameter pair ridge}\label{ssec:ridge}

\begin{figure}[h!]
\centering
\includegraphics[width=0.42\textwidth]{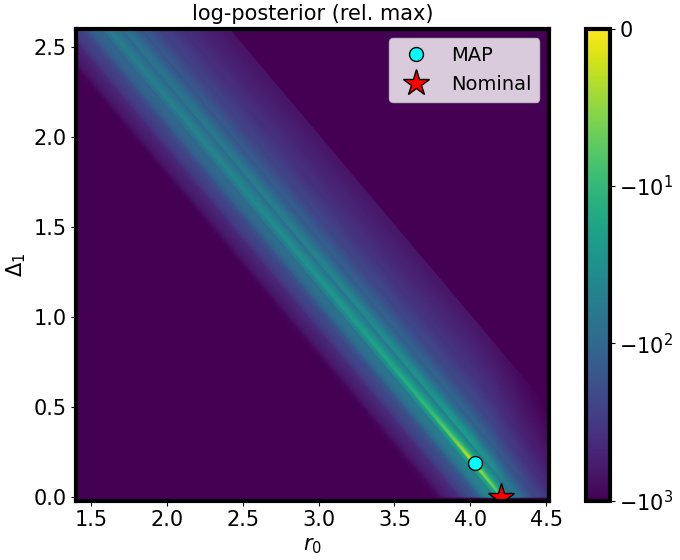}
\caption{The $(r_0,\Delta_1)$ surface for the two X-ray inspections at
$120\times120$, under the production weighting of
Section~\ref{ssec:weighting}. Shown is the exact log-posterior on a mesh in
$(r_0,\Delta_1)$ relative to its maximum, with the other four parameters held
at the joint MAP. The color scale is logarithmic, measured from the maximum.
}
\label{fig:ridge_grid}
\end{figure}

The dominant feature of every posterior in this work is that $r_0$ and
$\Delta_1$ are not separately determined. Figure~\ref{fig:ridge_grid} evaluates
the log-posterior exactly on a grid in $(r_0,\Delta_1)$, holding the other four
parameters at the joint MAP. The result is a narrow diagonal ridge along
$r_0 + \Delta_1 = \text{const}$, with the MAP and the nominal configuration
separated along its length rather than across its width.
This is the non-identifiability in the sense defined in~\cite{raue2009}. A ray
sees the total areal density along its path. Moving material from the air
core into the polyethylene shell at a fixed outer radius barely changes the
measured attenuation, because the SS-316 shell dominates the attenuation and the air/polyethylene
interface lies inside its shadow.
What the radiographs
determine well is where the polyethylene ends and, more importantly, 
where the steel begins, not where the air stops.

We summarize the elongation of the ridge by $\kappa = \sqrt{\lambda_{\max}/\lambda_{\min}}$, where
$\lambda_{\max} \geq \lambda_{\min}$ are the eigenvalues of the $2\times2$
posterior covariance of $(r_0,\Delta_1)$. This is the ratio of the posterior
standard deviations along and across the ridge, i.e. the square root of the
condition number of the covariance. It is about $14$ for both demonstration cases and ranges from $2.8$ to
$36.5$ across all configurations. A large $\kappa$ indicates that a linear combination of the two parameters is far better determined than the other, but
does not necessarily mean that either is accurate.

Two major consequences of this discovered non-identifiability ridge follow. First, $r_1 = r_0 + \Delta_1$ should be reported
rather than $r_0$ and $\Delta_1$ separately. The sum $r_1$ is stable across
weighting, resolution, and inspection choices, while the individual values of $r_0$ and $\Delta_1$ are not. This is a property of
the present object rather than of the measurement. Indeed, for the polyethylene
annulus the degeneracy largely disappears as we discover later in Section~\ref{ssec:poly}. Second, the results becomes a lot more prior-dominated since the likelihood does not resolve the position along the ridge well enough. For the two X-ray inspections at $120\times120$, a uniform prior in
$\vv{\xi}$ and a uniform prior in $\vv{\theta}$ give $\Delta_1 = 0.192$ and
$0.204$~cm, respectively. With all three inspections at $30\times30$, they give
$0.10$ and $0.62$~cm, while $r_1$ moves by under $0.02$~cm in both cases. Note also that a deterministic solve returns a single point on this ridge and gives no indication that the ridge exists, another critical argument for the Bayesian treatment.

\subsection{Weighting and resolution}\label{ssec:weighting_res}

The effect of the residual weighting described in Section~\ref{ssec:weighting} and the effect of resolution are
entangled. Table~\ref{tab:weighting} summarizes both studies for each X-ray
inspection alone and for the pair at the three detector resolutions.

\begin{table}[h!]
\centering
\caption{A summary of the weighting and resolution studies, for each X-ray
inspection alone and for the pair. The $r_1 = r_0 + \Delta_1$ columns give the
posterior median with its $90\%$ credible interval under the unweighted and the
weighted likelihood. The last column gives $\kappa$ of
Section~\ref{ssec:ridge} for the weighted likelihood.
Lengths are in cm, and the nominal value is $r_1 = 4.200$.}
\label{tab:weighting}
\small
\begin{tabular}{llccc}
\toprule
 & & unweighted & \multicolumn{2}{c}{weighted} \\
\cmidrule(lr){3-3}\cmidrule(lr){4-5}
inspection & res. & $r_1$ (90\% CI) & $r_1$ (90\% CI) & $\kappa$ \\
\midrule
4 MVp      & $30\times30$   & 4.788 [4.557, 5.012] & 4.320 [4.124, 4.415] & 12.2 \\
           & $60\times60$   & 4.904 [4.771, 4.959] & 4.269 [4.220, 4.320] & 11.0 \\
           & $120\times120$ & 4.941 [4.901, 4.960] & 4.210 [4.194, 4.272] &  6.1 \\
\midrule
7.5 MVp    & $30\times30$   & 4.249 [4.044, 4.484] & 4.123 [3.855, 4.384] & 13.6 \\
           & $60\times60$   & 4.253 [4.119, 4.373] & 4.078 [3.980, 4.194] & 30.1 \\
           & $120\times120$ & 4.240 [4.188, 4.297] & 4.101 [4.062, 4.166] & 36.5 \\
\midrule
both X-ray & $30\times30$   & 4.554 [4.434, 4.707] & 4.312 [4.110, 4.394] & 11.4 \\
           & $60\times60$   & 4.596 [4.407, 4.663] & 4.246 [4.209, 4.296] &  9.7 \\
           & $120\times120$ & 4.668 [4.615, 4.686] & 4.219 [4.205, 4.234] & 14.0 \\
\bottomrule
\end{tabular}
\end{table}

For 4~MVp alone, the two likelihoods disagree strongly. The weighted likelihood
approaches the nominal geometry as resolution improves
($r_1 = 4.320 \to 4.269 \to 4.210$ against the nominal $4.200$), while the unweighted one
moves away from it ($4.788 \to 4.904 \to 4.941$) and reports up to a $3.3$~cm
polyethylene shell that is not present. At the same time, the unweighted
credible interval narrows from $0.46$ to $0.06$~cm. Most of the added pixels
are background, so under uniform weighting more data leads to a more confident
wrong answer. The 7.5~MVp beam, which the steel attenuates much less, behaves
differently. The unweighted $r_1$ stays within $0.06$~cm of nominal at every
resolution and the weighted one within $0.13$~cm, while both place between $0.9$
and $1.8$~cm of polyethylene that is not present. Therefore, the failure of
uniform weighting is mostly due to the strongly attenuated 4~MVp data. It
carries over to the pair of X-ray inspections, with $r_1 = 4.554 \to 4.668$
unweighted against $4.312 \to 4.219$ weighted. The pair is the configuration of the demonstrations, so the
remainder of this section uses the weighted likelihood throughout.

\begin{figure}[h!]
\centering
\includegraphics[width=0.46\textwidth]{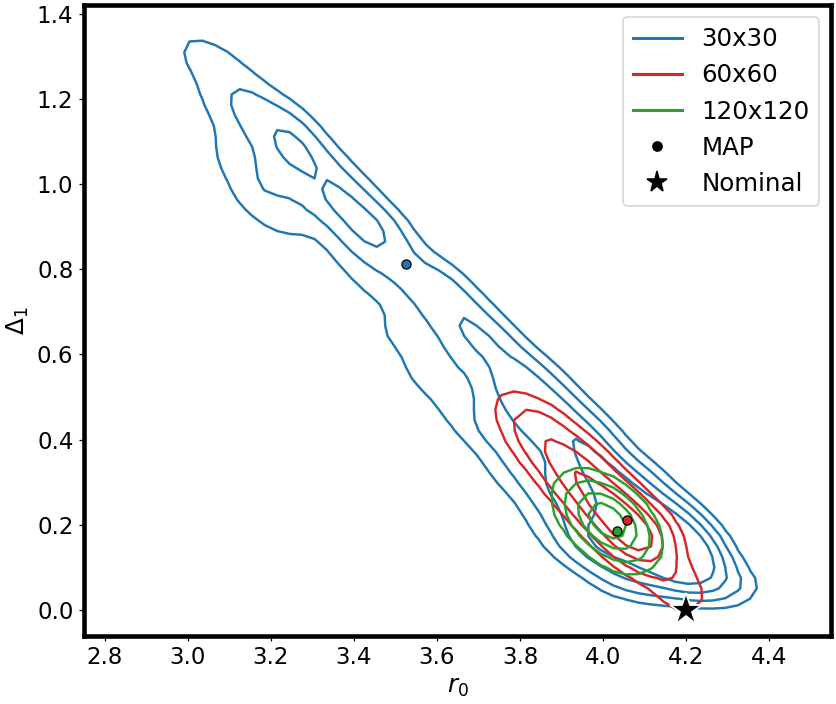}
\caption{Two-dimensional marginal posterior in $(r_0,\Delta_1)$ for both X-ray
inspections at three detector resolutions, one representative chain each,
drawn at the $25$, $50$, $75$ and $90\%$ credible levels. Filled circles
highlight per-chain MAP values.}
\label{fig:cmp_res}
\end{figure}

The weighted columns of Table~\ref{tab:weighting} and Figure~\ref{fig:cmp_res}
describe the resolution study. The
posterior contracts along the ridge as the detector is refined. The ridge direction is essentially unchanged between
$30\times30$ and $120\times120$, while its length shrinks by an order of
magnitude. Finer sampling therefore narrows the position along the ridge but
does not resolve the degeneracy.

The one-dimensional marginals and the reproducibility across chains are given
in Section~\ref{sm:res}. The marginals also show that the contraction is
monotone in every parameter, and that the secondary lobe of the $\Delta_1$
marginal near $1$~cm at $30\times30$ is gone by $120\times120$.

Note that the credible intervals narrow with
resolution while the offset between the posterior and the nominal geometry does
not. In fact, for $H$ with both X-ray inspections it grows, from $0.29$~cm at
$30\times30$ to $0.86$~cm at $120\times120$. At the finer resolutions the
nominal values for $\Delta_2$ and $H$ therefore lie outside the posterior
support. This is expected. The intervals quantify what the data says
\emph{given the model}, and the model error (spectrum, scatter, blur, and the
unmodeled pedestal and holes in the annular object) does not shrink when pixels are added. 
This model error sets a floor beyond which better sampling cannot reach.

\subsection{Inspection contributions} \label{ssec:insp}

We compare the seven inspection subsets at the $30\times30$ resolution native
to the neutron detector. These are each inspection alone, each pair, and all
three.
The full study, with its table and figures, is in Section~\ref{sm:insp}. We list the main findings here. Every subset lies on the same
$(r_0,\Delta_1)$ ridge. Adding a second or third inspection shortens the
credible region along it but does not rotate it or break the
degeneracy. The X-ray inspections carry most of the information on the radii.
Subsets with X-ray data agree on $r_1$ to within about $0.2$~cm, and adding the
neutron narrows the credible interval on $r_1$ by only about a fifth. In
contrast, the neutron inspection alone returns a very broad posterior, with a
$90\%$ credible interval on $r_1$ spanning $[3.99, 8.41]$~cm. This is due to its
poorer counting statistics and the weaker contrast between polyethylene and stainless
steel at $14.1$~MeV. The height is where the two modalities differ
systematically. Photon-only subsets return $H$ between $7.33$ and $7.40$~cm,
while every subset with neutron data returns a larger value, likely because the
neutron radiograph also registers the pedestal. With all
three inspections the two biases partly cancel and $H = 7.83$~cm comes closest
to the nominal $7.62$~cm. Overall, the neutron adds little to the
radii and moves the height, albeit partly due to the pedestal.

\subsection{A second target: the polyethylene annulus}\label{ssec:poly}

We also repeated some of the analysis with the polyethylene annulus instead of the steel one. The nominal values of the four shape parameters
are $[\,4.2,\; 2.4,\; 0.0,\; 10.16\,]$ with $\Delta_2 = 0$. This object is far more transparent than the steel annulus.
The neutron radiograph, the faintest of the three for steel, is the brightest
here, since polyethylene attenuates $14.1$~MeV neutrons more strongly than the
photons.

\begin{figure}[h!]
\centering
\begin{minipage}{0.49\textwidth}
\centering
\includegraphics[width=\textwidth]{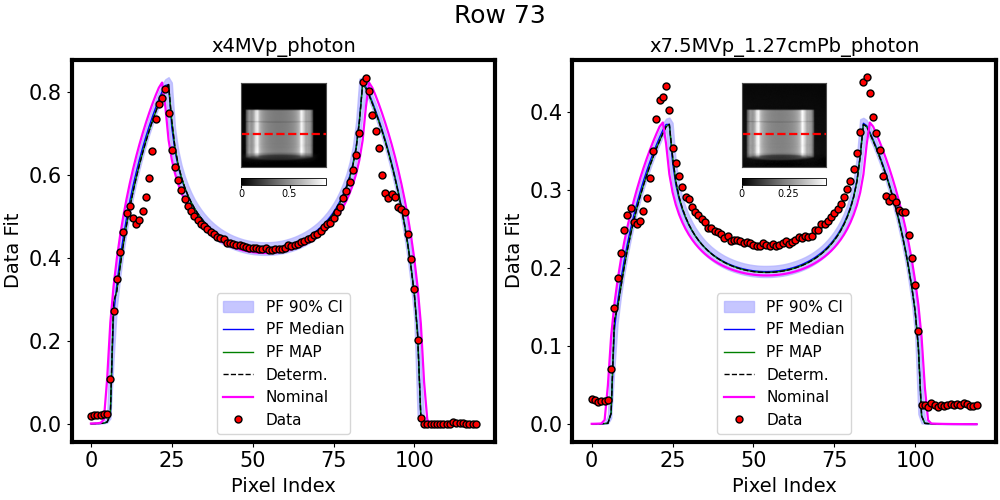}\\
\small (a)
\end{minipage}\hfill
\begin{minipage}{0.49\textwidth}
\centering
\includegraphics[width=\textwidth]{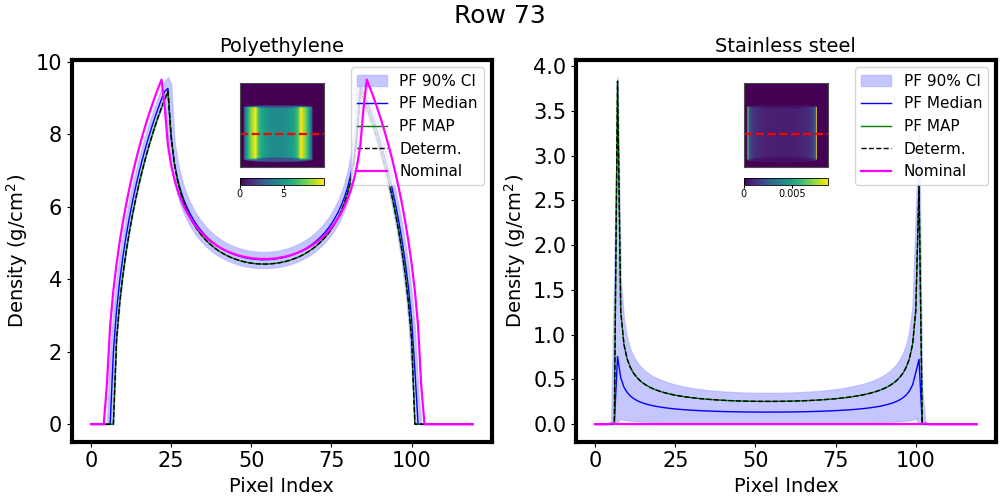}\\
\small (b)
\end{minipage}
\caption{Demonstration for the poly target, unweighted, both X-ray inspections
at $120\times120$, along detector row 73. (a) Posterior predictive
log-attenuation for the 4~MVp (left) and 7.5~MVp (right) inspections.
(b) The same posterior pushed forward to areal density for polyethylene (left)
and steel (right), with the $90\%$ credible band. The object
contains no steel.}
\label{fig:poly_demo}
\end{figure}

Figure~\ref{fig:poly_demo} repeats the demonstration of Section~\ref{ssec:demo}
for this target under the unweighted likelihood, which the rest of this section
shows to be the more appropriate one here. Two differences stand out. First,
prediction, data, and nominal geometry lie on top of one another in
Figure~\ref{fig:poly_demo}(a), unlike for the steel annulus in Figure~\ref{fig:demo_shade}(a). This is largely due to the transparency of the
polyethylene annulus. For the opaque steel annulus, the residual scatter that
remains after descattering~\cite{campbell2025} weighs more heavily in the
misfit. Second, the roles of the two materials are reversed as shown in Figure~\ref{fig:poly_demo}(b). Polyethylene is determined to within a few
percent at the shell walls, with the nominal profile inside its band.
Steel, not present in the object, is returned at a few tenths of a g/cm$^2$ with a band as wide as the value itself.

In Figure~\ref{fig:poly_demo}(a), the 7.5~MVp data sits slightly above zero in
the background, away from the annulus, while the 4~MVp data is at zero there.
This offset is a feature of the measured data that the forward model does not
represent. It is small and nearly uniform, about $0.015$ in log-attenuation,
i.e. about $3\%$ of the 7.5~MVp shell peak. Moreover, it carries essentially no
geometric information. In the background the forward model predicts zero
attenuation for every admissible geometry, so a uniform offset there adds the
same constant to the misfit regardless of the parameters. Under the object, the
same offset acts as a small additional attenuation. We removed it from the
7.5~MVp data, re-optimized, and confirmed that the inferred geometry is largely
unchanged. The offset therefore does not affect the results or the conclusions here.

The $(r_0,\Delta_1)$ degeneracy of the steel annulus described in Section~\ref{ssec:ridge} is essentially absent for this target. Over the thirteen distinct configurations of the resolution and inspection studies,
$\kappa$ falls from a median of $11.4$ for steel to $2.2$, and its range
narrows from $2.8$--$36.5$ to $1.8$--$2.8$ (the one overlap, steel neutron-only,
is explained in Section~\ref{sm:poly_more}). The exact log-posterior on a grid in
$(r_0,\Delta_1)$ falls away in every direction from a single maximum, and with
detector resolution the posterior contracts in both directions rather than only
along a ridge (Figures~\ref{fig:poly_ridge} and~\ref{fig:poly_res}). The reason lies in the
attenuation. In the steel object the SS-316 shell dominates the attenuation, and
the air/polyethylene interface lies inside its shadow where the data cannot
locate it. In the poly object, by contrast, the polyethylene shell \emph{is}
the signal and its inner boundary is measured directly. The degeneracy therefore arises when a
weakly attenuating interface is masked by a strongly attenuating one.

The weighting result of Section~\ref{ssec:weighting_res} does not carry over to
this target. Table~\ref{tab:poly} shows results with both likelihoods. They agree on the
radii for 4~MVp and for the X-ray pair, but with neutron data the weighted
likelihood returns $\Delta_1 \approx 4.7$~cm compared to the nominal $2.4$.
Moreover, in six of the seven configurations more than $5\%$ of its posterior
mass lies against a prior bound, so these values are set by the prior box
rather than by the data.
A plausible reason is that $a$ is an absolute number applied to two targets of
very different brightness. Since $\sigma = a$ at the brightest pixels
(Eq.~\eqref{eq:sigma}), $a = 0.1$ is under $3\%$ of the 4~MVp peak of $3.53$ at $30\times30$ for
the steel annulus but $12\%$ of the peak of $0.82$ for the poly annulus, where
the shell walls lie much closer to the assumed noise. The parameters $a$ and $b$
thus encode an expected contrast and have to be reset when the contrast changes.
For this lower-contrast target the unweighted likelihood performs better.
Section~\ref{sm:poly_more} gives the details and two further weightings we tried.

\begin{table}[h!]
\centering
\caption{Posterior medians for the poly target under both weightings. Entries
marked $\dagger$ have more than $5\%$ of posterior mass against an upper prior
bound.}
\label{tab:poly}
\begin{tabular}{lcccc@{\hskip 2em}cccc}
\toprule
& \multicolumn{4}{c}{unweighted} & \multicolumn{4}{c}{weighted} \\
\cmidrule(lr){2-5}\cmidrule(lr){6-9}
inspections & $r_0$ & $\Delta_1$ & $\Delta_2$ & $H$
            & $r_0$ & $\Delta_1$ & $\Delta_2$ & $H$ \\
\midrule
4 MVp             & 4.042 & 2.107 & 0.035 &  8.842 & 3.897$^\dagger$ & 2.248 & 0.076 & 13.834 \\
7.5 MVp           & 5.513 & 1.729 & 0.073 &  9.477 & 6.403$^\dagger$ & 2.932 & 0.154 & 15.222 \\
neutron           & 3.775 & 2.569 & 0.113 & 13.476 & 9.638$^\dagger$ & 3.144 & 1.296 & 11.864 \\
both X-ray        & 3.998 & 2.192 & 0.034 &  8.886 & 3.886 & 2.222 & 0.066 & 13.795 \\
4 MVp + n         & 3.944 & 2.462 & 0.007 & 13.528 & 3.152 & 4.720$^\dagger$ & 0.033 & 12.152 \\
7.5 MVp + n       & 3.813 & 2.677 & 0.023 & 13.453 & 3.095 & 4.637$^\dagger$ & 0.138 & 12.039 \\
all three         & 3.953 & 2.446 & 0.007 & 13.475 & 3.023 & 4.810$^\dagger$ & 0.031 & 12.140 \\
\midrule
nominal           & 4.200 & 2.400 & 0.000 & 10.160 & 4.200 & 2.400 & 0.000 & 10.160 \\
\bottomrule
\end{tabular}
\end{table}

The material confusion also runs in one direction. For the steel object, the
inference placed $\Delta_1$ between $0.06$ and $1.8$~cm of polyethylene where
there was none. The poly object shows no matching confusion about steel.
Across the same thirteen configurations under both weightings,
$\Delta_2$ stays between $0.007$ and $0.15$~cm compared to the nominal zero, except
for the prior-truncated, neutron-only weighted case. At these energies a thin
layer of steel can imitate a thick layer of polyethylene in a single
projection, while the converse requires more polyethylene than the outer radius
permits. This data therefore supports a statement that the object contains no
dense, strongly attenuating material such as 
steel more firmly than a statement
that it contains no light material such as polyethylene.

The roles of the probes change as well. Unlike the steel target case, the neutron is informative about the polyethylene radii.
On its own it constrains the outer radius $r_1$ about as well as the 4~MVp data,
with $90\%$ credible intervals of about $0.9$~cm. Added to the X-ray data, it
roughly halves that interval, to about $0.45$~cm.

As with the steel object, the photon-only configurations return a height well
below nominal ($8.84$ to $9.48$~cm compared to the nominal $10.16$) and those with neutron data
well above ($13.45$ to $13.53$~cm), consistent with the pedestal explanation of
Section~\ref{ssec:insp}. The split is wider than for steel. Polyethylene
attenuates the neutrons more strongly than the photons, so the neutron data
dominates the misfit and its pedestal-inflated height prevails whenever it is
included.

Overall, uncertainty in a pushed-forward field takes two forms. It
either outlines a boundary, when the amount of material is known and only its
extent is in doubt, or fills the footprint, when the amount itself is
undetermined. The dominant attenuator
shows the first, which is why the two
exchange roles between the two targets.

\section{Conclusions}\label{sec:concl}

We have posed radiographic material reconstruction as Bayesian inference over a
six-parameter geometric description of the object, and carried it through
end-to-end. The pipeline combines a polychromatic forward model with scatter and
blur correction, a Softplus reparameterization that removes the positivity
constraints, a weighted Gaussian likelihood, and adaptive MCMC. We applied it to two annular targets
measured with three interrogating beams, and used the posteriors to ask not
only what each object is, but what the measurement is able to say about it. The main
finding is that the posterior, rather than a point estimate, reveals what the
measurement determines. Identifiability is limited here by the material layout
rather than by the number of pixels or beams, accuracy is limited by model error,
and the value of each beam depends on the object. Furthermore, the sampling makes
the deterministic estimate trustworthy in the first place, rather than merely
equipping it with uncertainty after the fact.

The idea itself is not new. Inferring a geometric model directly from
radiographs, with confidence intervals attached, goes back to the Bayes
Inference Engine \cite{cunningham1995}. What this work adds is the
combination of multimodal data, a polychromatic forward model, a full posterior,
and a systematic account of what the measurement determines. The closest
current analogue is Meles et al.~\cite{meles2022}, who reduce a tomographic
parameterization to a low-dimensional one for similar reasons. Their
parameterization is data-driven, while ours is the object's own construction.
The latter is interpretable without a reconstruction step but assumes the shape
family.
Nguyen-Fotiadis et al.~\cite{bayesfuse2025} reach the same diagnosis of dense continuous inversion discretizing the material field rather than
geometrizing it. 

Geometric reparameterization plays a role as a form of regularization and dimensionality 
reduction. Describing the object by six shape parameters instead of a per-pixel density
field replaces tens of thousands of unknowns with a handful. The immediate
benefit is that no penalty such as total variation is needed, since the problem
is well posed by construction rather than by regularization. The larger benefit is that the
posterior becomes tractable at all. We work with a six-dimensional covariance, 
while Adaptive Metropolis over the field would
need a dense proposal covariance over those tens of thousands of unknowns. 

Deterministic optimization proved harder than expected. A blind L-BFGS-B multistart
of $40$ restarts failed to reach the best known optimum in $95\%$ of runs, and
even $100$ to $400$ restarts fell short in nearly half of the configurations. Restarting instead from points the chain had already visited closed the
gap everywhere. Sampling here is not a diagnostic added to the optimizer
after the fact. It is what makes the optimizer trustworthy. The failed solves
end at genuine local minima. These are partly created by the pixelated ray
tracing, which makes the objective non-smooth wherever a boundary crosses a
ray's tangent point.

The $(r_0,\Delta_1)$ ridge of Section~\ref{ssec:ridge} is a key finding. Unlike the
isolated local minima above, it is a continuous direction along which the posterior
barely changes. For the steel annulus the data fixes the outer
radius $r_1 = r_0 + \Delta_1$ and leaves the split between the air core and the
polyethylene shell weakly identifiable~\cite{raue2009}. The posterior is not exactly flat along the
ridge, but it is flat enough over the relevant range that the data cannot order the
candidates along it. A deterministic solve returns one point on the ridge and
gives no indication that the ridge is there. 
Furthermore, the 
ridge is a consequence of the object rather than of the measurement. For the
polyethylene annulus, where the polyethylene is the dominant attenuator rather
than the hidden one, both radii are separately determined and the square-root condition number
of their posterior covariance drops by about a factor of five. The degeneracy appears when a weakly
attenuating interface sits in the shadow of a strongly attenuating one, and it
disappears when it does not. This material confusion runs in one direction. The steel object drew a phantom
polyethylene shell where there is none, while the poly object showed no
matching confusion about steel. A thin layer of dense material can imitate a
thick layer of light material in a single projection, whereas the converse
needs more light material than the prior range of the outer 
radius allows. Ruling out a dense material is therefore better supported by this
data than ruling out a light one.

The pushed-forward density fields make the same point physically, and separate
two kinds of uncertainty that are easily conflated. For the dominant attenuator
the uncertainty outlines the boundaries. The amount of material is known, while
a boundary position such as a radius or the height is not. For the subordinate
material the uncertainty fills the footprint, as the amount itself is open. One is a question about a
dimension, the other about whether the material is present, and a point
estimate states neither. The pattern narrows with resolution without changing
character, survives every weighting we tried, and reverses only when the
material configuration changes.

Increasing the detector resolution shrinks the posterior along the ridge without rotating
it, so finer sampling improves position rather than identifiability. The residual
weighting is a modeling choice, not a noise estimate, and it has to be made
per target and even per beam. For the steel object it helps when the strongly
attenuated 4~MVp data is included and makes little difference to $r_1$ for
7.5~MVp alone. For the low-contrast poly object the weighting of the residuals makes the inference worse. The value of the
neutron depends on the target as well. For the steel object it adds little to the
radii and is too broad to be used on its own. For the polyethylene object, which
attenuates the neutrons strongly, it is about as informative as the 4~MVp data and
roughly halves the credible interval on the outer radius when added to the X-ray
data. For both targets it raises the height, largely due to the pedestal the object sits on. 

The object as measured is not necessarily within the modeled class of shapes. 
The cylinder rests on a pedestal that the neutron beam registers and the forward model does not
represent, and the model can absorb it only by making the cylinder taller.
Every photon-only configuration returns a height below nominal and every
configuration with neutron data returns one above, for both targets. The steel shell
thickness comes out low as well, by margins far exceeding the credible
intervals, so these are discrepancies between model and data rather than
sampling uncertainty. At the finer resolutions the confidence intervals narrow faster than
the discrepancy does. This is to be expected, since the intervals are
conditional on the model, and model error sets a floor which we can not go beyond by simply adding pixels. Further, the real object has holes where the areal densities are
maximal. These holes likely also drive the confusion for the steel annulus,
where a thin inner annulus of poly is estimated where none exists. Under heavy attenuation by the steel, a small hole can look like a thin layer
of a weakly attenuating material such as polyethylene. We therefore treat the nominal dimensions as a reference, not necessarily as a
ground truth compared to which the method is evaluated.

There are several avenues for improvement. The weighting should be inferred 
within a full Bayesian framework rather than swept, with
hyperpriors on $(a,b)$ replacing the most hand-tuned element of the pipeline.
Note that this requires $\sigma$ to depend on the predicted rather than the
observed data, so that the likelihood remains a proper density in $\mathbf{d}$.
The model discrepancy can be quantified with the help of more complex
likelihood forms, for example by embedding the model error in the model
itself~\cite{sargsyan2019}, which would keep the credible intervals from
shrinking below the model-error floor.
The inspection study is a brute-force enumeration of
a small design space, and expected information gain would indicate which
inspections to acquire without running them all. Where the shape family is
unknown, level-set and parametric level-set representations
\cite{iglesias2015, aghasi2011} are the natural fallback. A learned
low-dimensional parameterization is another option, potentially at the cost of
interpretability.
Amortized inference~\cite{cranmer2020, radev2022} would be needed if the
pipeline had to run online per object in the field. For six parameters and a cheap forward model, MCMC is
entirely adequate offline. Finally, one can consider more materials and
geometries. Objects with more than two materials need a larger material basis,
while layered or eccentric objects would test whether the degeneracy structure
reported here generalizes.

\section*{Acknowledgments}
This work was supported by the U.S. Department of Energy (DOE) through
the Los Alamos National Laboratory (LANL) and used resources provided by the
LANL Institutional Computing Program. LANL is operated by Triad National
Security, LLC, for the National Nuclear Security Administration of the U.S. DOE
(Contract No.~89233218CNA000001). Research presented in this article was
supported by the Laboratory Directed Research and Development program of Los
Alamos National Laboratory under project number 20250870ER.

This work was also supported by Sandia National Laboratories' Laboratory
Directed Research and Development (LDRD) program. This article has been
coauthored by employees of National Technology \& Engineering Solutions of
Sandia, LLC under Contract No.~\mbox{DE-NA0003525} with the U.S. Department of
Energy (DOE).

The research in this paper was conducted under the Laboratory
Directed Research and Development Program at Pacific Northwest National
Laboratory, a multiprogram national laboratory operated by Battelle for the
U.S. Department of Energy.

During the preparation of this manuscript, the authors used Claude Code
(Anthropic), with the Claude Opus 5.5 and Claude Sonnet 4.6 models, to help edit
the text, to script around the uncertainty quantification tools for some of the
studies, to prepare plots and the reproduction package, and to confirm the numbers
quoted in the text against the computed results. The authors reviewed and
verified all AI-assisted output and take full responsibility for the content of
this article.

The authors declare no competing interests.

\section*{Data availability}
The data that support the findings of this study are available from the
corresponding author upon request.

\bibliographystyle{unsrtnat}
\bibliography{references}

\clearpage
\setcounter{section}{0}
\setcounter{figure}{0}
\setcounter{table}{0}
\setcounter{equation}{0}
\renewcommand{\thesection}{S\arabic{section}}
\renewcommand{\thefigure}{S\arabic{figure}}
\renewcommand{\thetable}{S\arabic{table}}
\renewcommand{\theequation}{S\arabic{equation}}
\renewcommand{\theHsection}{S\arabic{section}}
\renewcommand{\theHfigure}{S\arabic{figure}}
\renewcommand{\theHtable}{S\arabic{table}}
\renewcommand{\theHequation}{S\arabic{equation}}

\begin{center}
{\Large\bfseries Supplementary material}
\end{center}

These materials collect results that support the main text but are not needed
to follow it. Each section complements one subsection of
Section~\ref{sec:results}, in the same order. Sections, figures and tables
numbered without the prefix S refer to the main text.

\section{Demonstration: two X-ray inspections at $120\times120$}
\label{sm:demo}

This section complements Section~\ref{ssec:demo} with the MCMC traces and the
areal-density fields of its demonstration case, the 4~MVp and 7.5~MVp
inspections together at $120\times120$.

\subsection{MCMC traces}
\label{sm:demo_trace}

\begin{figure}[h!]
\centering
\includegraphics[width=\textwidth]{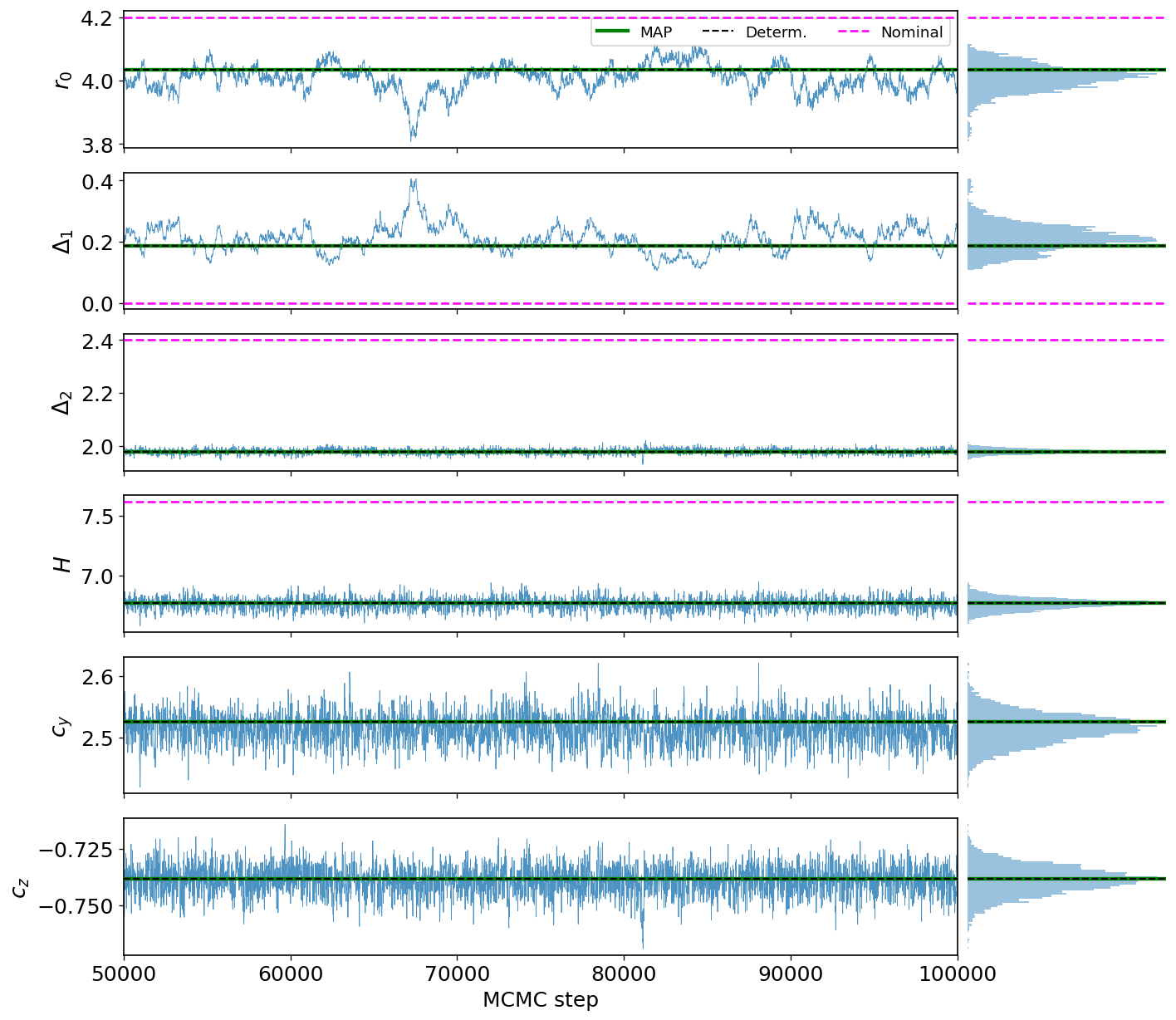}
\caption{MCMC traces for the two X-ray inspection case, one parameter per row.
Only the retained samples are shown: the second half of the chain at every tenth step, which is the set all reported statistics use. The deterministic optimum coincides with the MAP. Magenta nominal values are drawn only for the four shape parameters, since the centering offsets have no specified value.}
\label{fig:demo_trace}
\end{figure}

Figure~\ref{fig:demo_trace} shows the MCMC trace of each parameter with its
marginal alongside, plotted in the geometric variables $\vv{\theta} = \mathcal{S}(\vv{\xi})$.
The traces are stationary and free of drift, as expected for a chain initialized
at the deterministic optimum. Excursions in $r_0$ and $\Delta_1$ are visibly
slower and larger than in the other four parameters. This is the first sign of
the $(r_0,\Delta_1)$ ridge of Section~\ref{ssec:ridge}: the sampler moves freely
along the direction that leaves $r_1 = r_0 + \Delta_1$ unchanged.

Two reference levels are drawn on every panel. The MAP and the deterministic
optimum coincide, as stated in Section~\ref{ssec:det_hard}, so the black dashes
sit directly on the green. A nominal value exists only for the four shape
parameters. The centering offsets $c_y$ and $c_z$ describe where the object
happened to sit in the beam and were never specified. All four nominal values
lie outside the sampled range, at the edge of their panels. This is the same
gap between model and measurement that Table~\ref{tab:demo} reports
numerically.

\subsection{Areal-density fields}
\label{sm:demo_dens}

\begin{figure}[h!]
\centering
\includegraphics[width=0.82\textwidth]{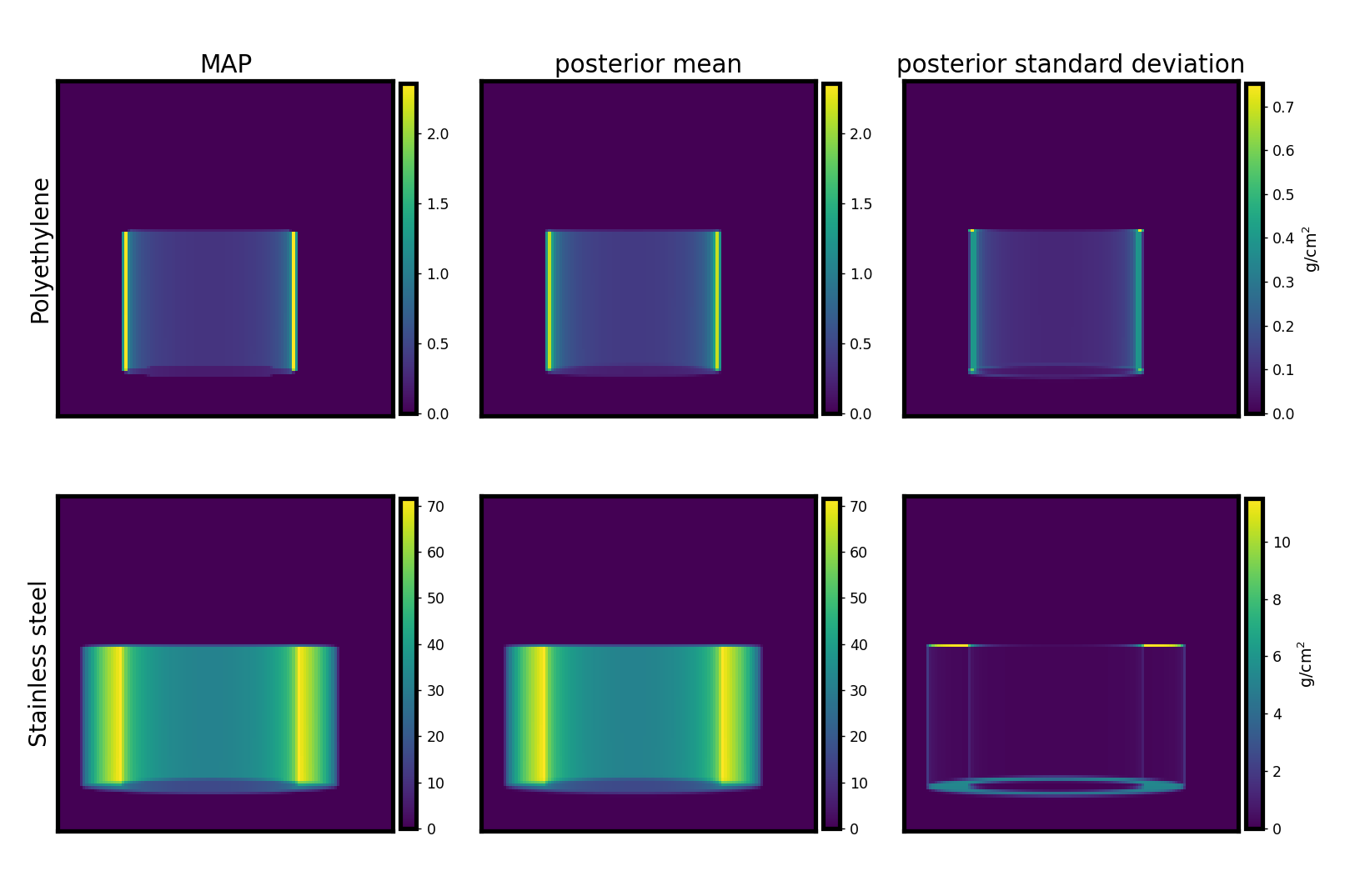}
\caption{Push-forward of the posterior to areal-density fields, the two X-ray inspection case: MAP, posterior mean and posterior standard deviation for polyethylene
(top) and SS-316 (bottom). Within each row the MAP and mean share a color
scale; the standard deviation has its own, being one to two orders of magnitude
smaller. SS-316 uncertainty concentrates at the shell boundaries, while polyethylene uncertainty is visible across the whole footprint.}
\label{fig:demo_density}
\end{figure}

Figure~\ref{fig:demo_density} extends the row-62 profiles of
Figure~\ref{fig:demo_shade}(b) to the whole detector.
The MAP and posterior mean are visually indistinguishable, as one expects for
such a tight posterior, so the standard-deviation panels carry the information.
They differ between the two materials. For SS-316 the uncertainty is confined
to the object's boundaries, reaching $11.5$~g/cm$^2$ on the flat end faces,
whose position in the image is set by $H$ and the vertical offset $c_y$. It
falls to about $0.2$~g/cm$^2$ along the bright ridge where the projected steel
is thickest. For polyethylene the uncertainty is spread across the whole
footprint, at about a fifth of the local areal density: $0.40$ against a mean of
$2.15$~g/cm$^2$ on the ridge, and $0.08$ against $0.40$ at the center. What is
uncertain for polyethylene is not where the shell ends but how much of it is
present. This is the $(r_0,\Delta_1)$ ridge again, seen across the whole
detector.

\section{Demonstration: all inspections at $30\times30$}
\label{sm:nn}

This section complements Section~\ref{ssec:demo_neutron} with the posterior
predictive fit and the areal-density push-forward of its demonstration case.

\begin{figure}[h!]
\centering
\includegraphics[width=0.82\textwidth]{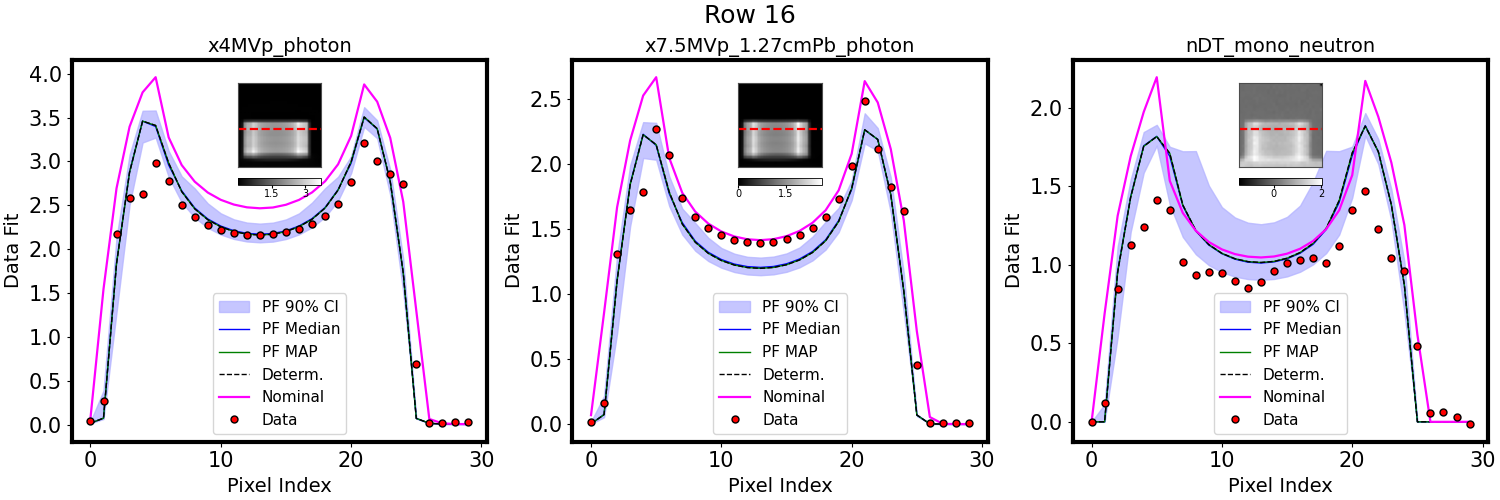}
\caption{Posterior predictive log-attenuation along detector row 16 with all
three inspections at $30\times30$, in the format of
Figure~\ref{fig:demo_shade}(a).}
\label{fig:nn_datafit}
\end{figure}

Figure~\ref{fig:nn_datafit} shows all three radiographs against the posterior
push-forward. Unlike at $120\times120$, where the credible band was narrower
than the plotted line (Figure~\ref{fig:demo_shade}(a)), the band is now
visible. It is widest across the interior of the neutron panel, where the
root-mean-square error is also largest, $0.44$ against $0.41$ for the 4~MVp and
$0.23$ for the 7.5~MVp inspection. As noted in Section~\ref{ssec:demo_neutron},
the neutron constrains the shell interior least.

\begin{figure}[h!]
\centering
\includegraphics[width=0.66\textwidth]{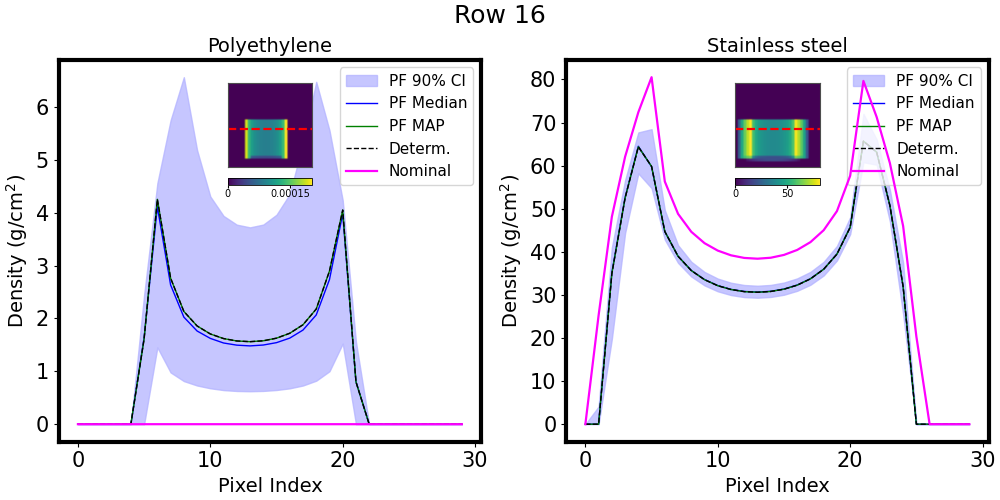}
\caption{Areal density along detector row 16 with all three inspections at
$30\times30$, for polyethylene (left) and SS-316 (right), with the $90\%$
credible band. Both bands are substantially wider than for the two X-ray
inspections at $120\times120$ (Figure~\ref{fig:demo_shade}(b)). Inset: the nominal areal density field for that
material, with the plotted row marked in dashed red.}
\label{fig:demo_nn_dens}
\end{figure}

Figure~\ref{fig:demo_nn_dens} shows the predicted areal density along detector
row 16. At the shell peak the SS-316 band spans $60.8$ to $72.0$~g/cm$^2$ about a median of $65.6$, some $17\%$
of the median against $1\%$ at $120\times120$.
Polyethylene widens over the same comparison from $50\%$ to nearly $80\%$.
SS-316 still dominates the attenuation and remains the better determined
material, but by a much smaller margin.

\begin{figure}[h!]
\centering
\includegraphics[width=0.82\textwidth]{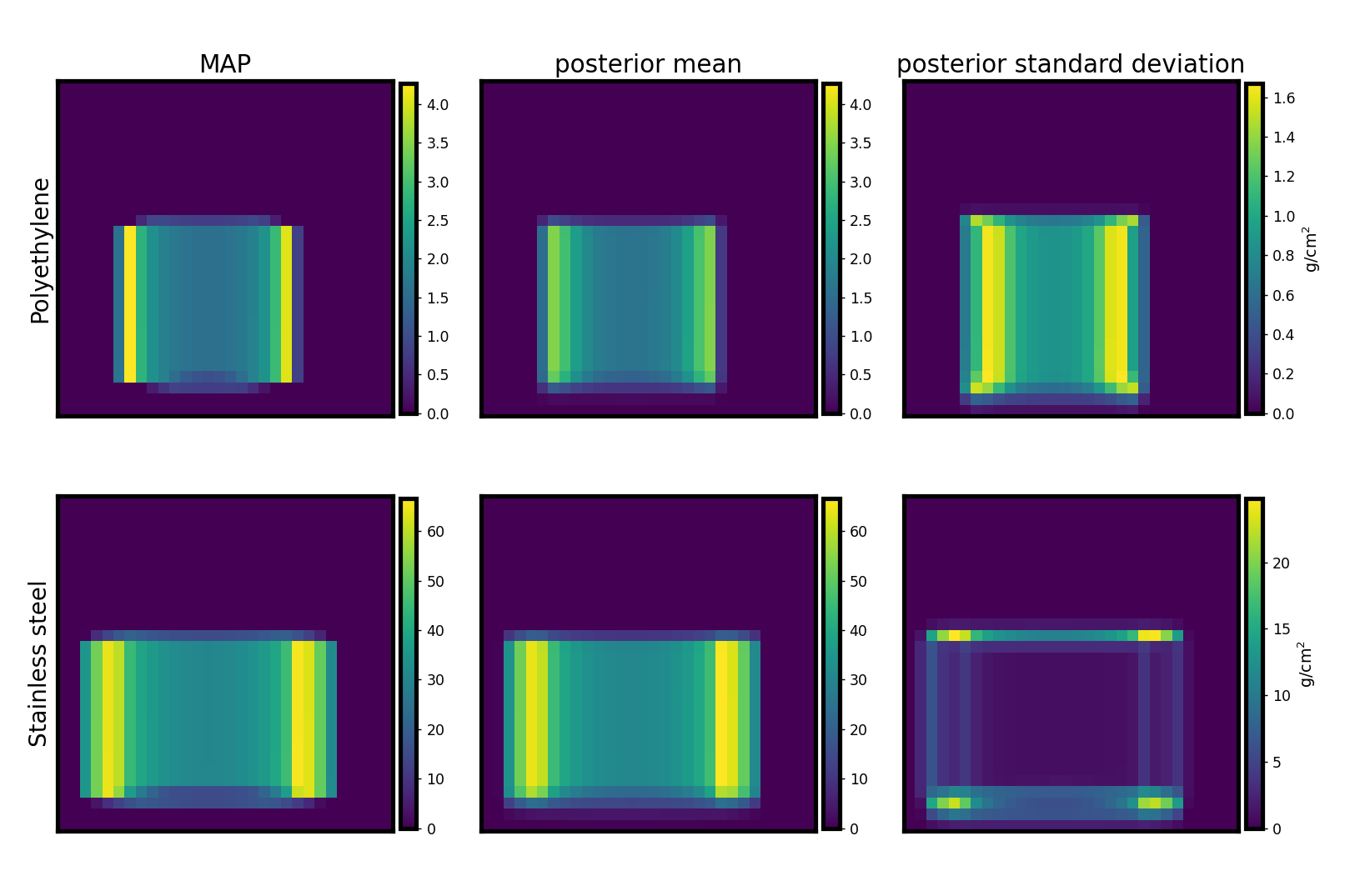}
\caption{Push-forward density fields with all three inspections at
$30\times30$: MAP, posterior mean and posterior standard deviation for
polyethylene (top) and SS-316 (bottom). Within each row the MAP and mean share a
color scale; the standard deviation has its own. Both materials
carry substantially more uncertainty than at $120\times120$
(Figure~\ref{fig:demo_density}), and the SS-316
interior is no longer determined to within a fraction of a g/cm$^2$.}
\label{fig:nn_density}
\end{figure}

The density fields are in Figure~\ref{fig:nn_density}. The pattern is the same
as at $120\times120$ (Figure~\ref{fig:demo_density}), with SS-316 uncertain at
its boundaries and polyethylene uncertain throughout. Both uncertainties grow
substantially, largely because of the lower resolution and the smaller amount
of data. The SS-316 standard deviation rises from $11.5$ to
$24.8$~g/cm$^2$ on the flat end faces and from $0.2$ to
$3.7$~g/cm$^2$ along the ridge where the projected steel is thickest. The second
change is much larger in relative terms, as the spread along the ridge goes from
$0.3\%$ of the local areal density to $5.5\%$.

\section{Resolution study: marginals and chain reproducibility}
\label{sm:res}

\begin{figure}[h!]
\centering
\includegraphics[width=0.82\textwidth]{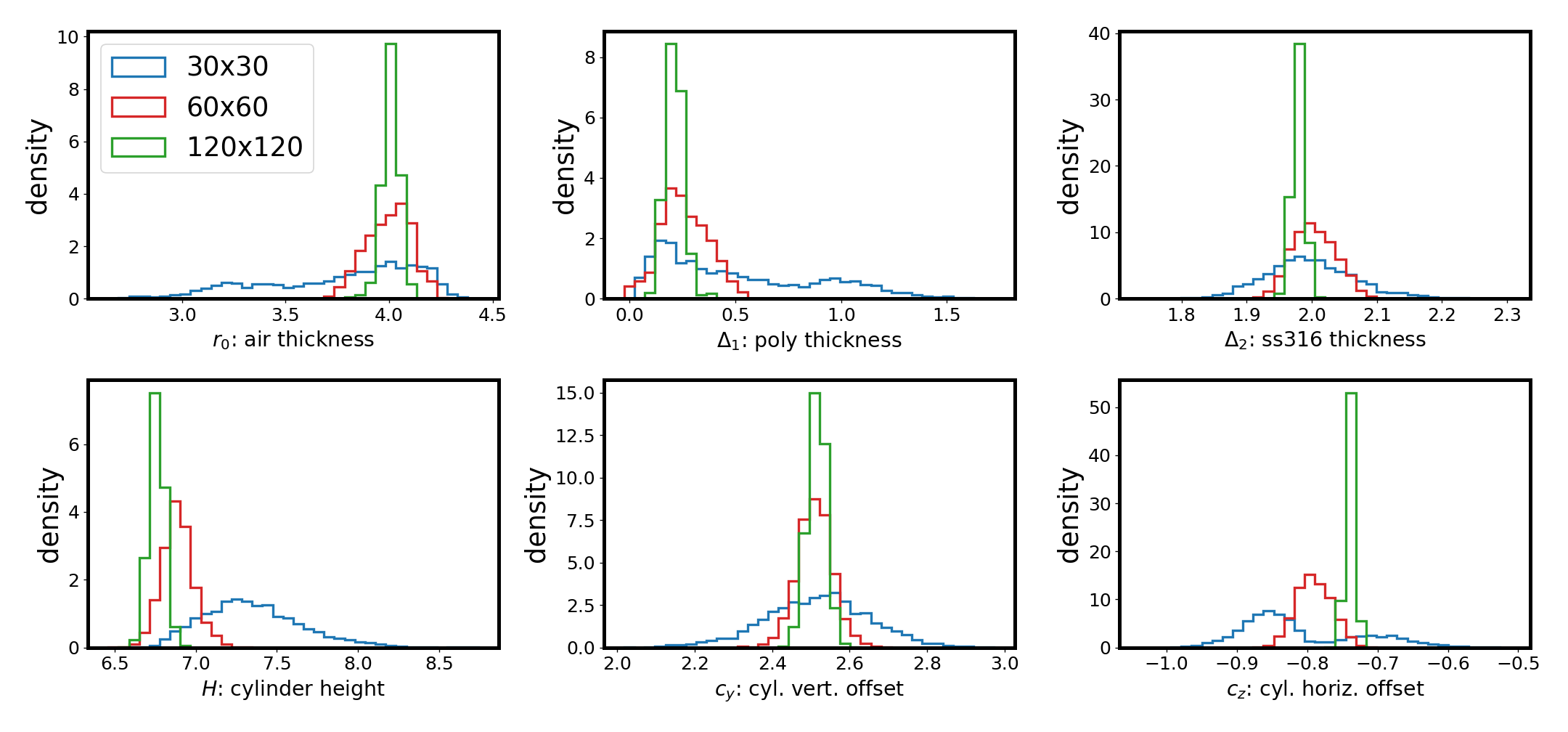}
\caption{One-dimensional posterior marginals for both X-ray inspections at
three detector resolutions. Contraction is monotone in all six parameters; the
secondary lobe in $\Delta_1$ at $30\times30$ is gone by $120\times120$.}
\label{fig:pdens_res}
\end{figure}

This section complements Section~\ref{ssec:weighting_res}.
Figure~\ref{fig:pdens_res} shows the contraction of Figure~\ref{fig:cmp_res}
parameter by parameter. The contraction is monotone in every parameter,
including the two center offsets. These are not part of the ridge and simply
become better constrained as pixels are added. The $\Delta_1$ marginal at
$30\times30$ has a distinct secondary lobe near $1$~cm, which is gone by
$120\times120$.

Table~\ref{tab:res_chains} measures how well the five chains of each
configuration in Table~\ref{tab:weighting} agree, as the standard deviation of
their medians. The sum and the split behave differently. For $r_1$ the chains
agree to within $0.006$~cm, at every resolution. For $\Delta_1$ they do not.
For 7.5~MVp alone the standard deviation lies between $0.26$ and $0.53$~cm,
with the per-chain medians scattered most at $60\times60$ and still by
$0.26$~cm at $120\times120$. For both X-ray inspections together the scatter
falls from $0.084$~cm at $30\times30$ to $0.003$~cm at $120\times120$. Refining
the detector therefore pins down the sum $r_1$ long before the split. For
4~MVp alone and for the pair the split settles, if slowly, while for 7.5~MVp
alone it shows no sign of settling up to $120\times120$.

\begin{table}[h!]
\centering
\caption{Seed-to-seed reproducibility in the resolution study, weighted
likelihood: the standard deviation of the five per-chain medians of $r_1$ and of
$\Delta_1$, in cm, for the configurations of Table~\ref{tab:weighting}.}
\label{tab:res_chains}
\begin{tabular}{llcc}
\toprule
inspection & res. & $r_1$ & $\Delta_1$ \\
\midrule
4 MVp      & $30\times30$   & 0.002 & 0.077 \\
           & $60\times60$   & 0.006 & 0.040 \\
           & $120\times120$ & 0.002 & 0.024 \\
\midrule
7.5 MVp    & $30\times30$   & 0.005 & 0.333 \\
           & $60\times60$   & 0.002 & 0.530 \\
           & $120\times120$ & 0.003 & 0.259 \\
\midrule
both X-ray & $30\times30$   & 0.004 & 0.084 \\
           & $60\times60$   & 0.004 & 0.038 \\
           & $120\times120$ & 0.000 & 0.003 \\
\bottomrule
\end{tabular}
\end{table}

\section{Inspection contributions}
\label{sm:insp}

\begin{figure}[h!]
\centering
\includegraphics[width=0.5\textwidth]{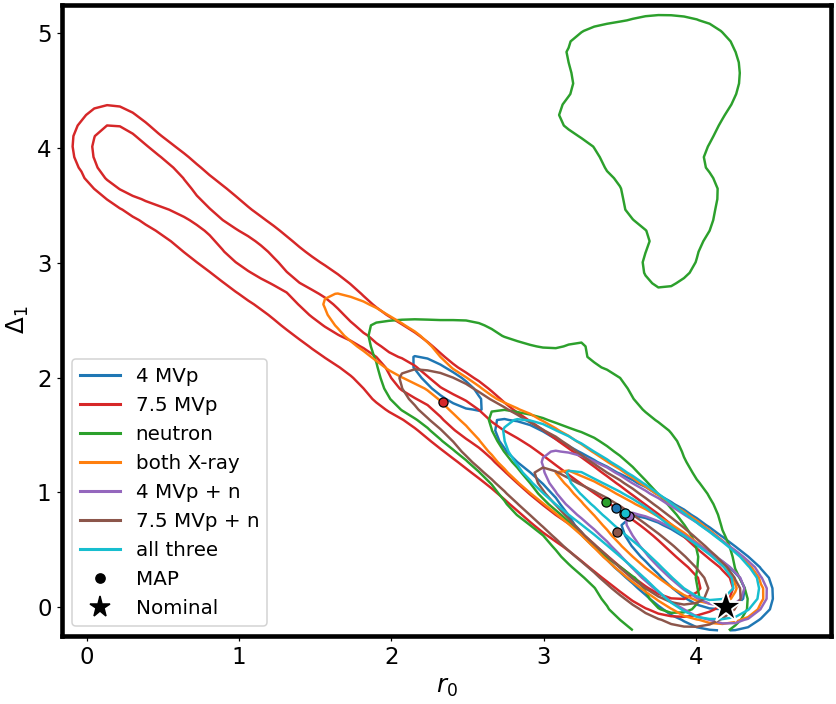}
\caption{Two-dimensional marginal posterior in $(r_0,\Delta_1)$ for the seven
inspection subsets at $30\times30$, at the $50$ and $90\%$ credible levels,
one representative chain per subset (the chain whose median is closest to the
across-seed median).}
\label{fig:cmp_insp}
\end{figure}

\begin{figure}[h!]
\centering
\includegraphics[width=0.82\textwidth]{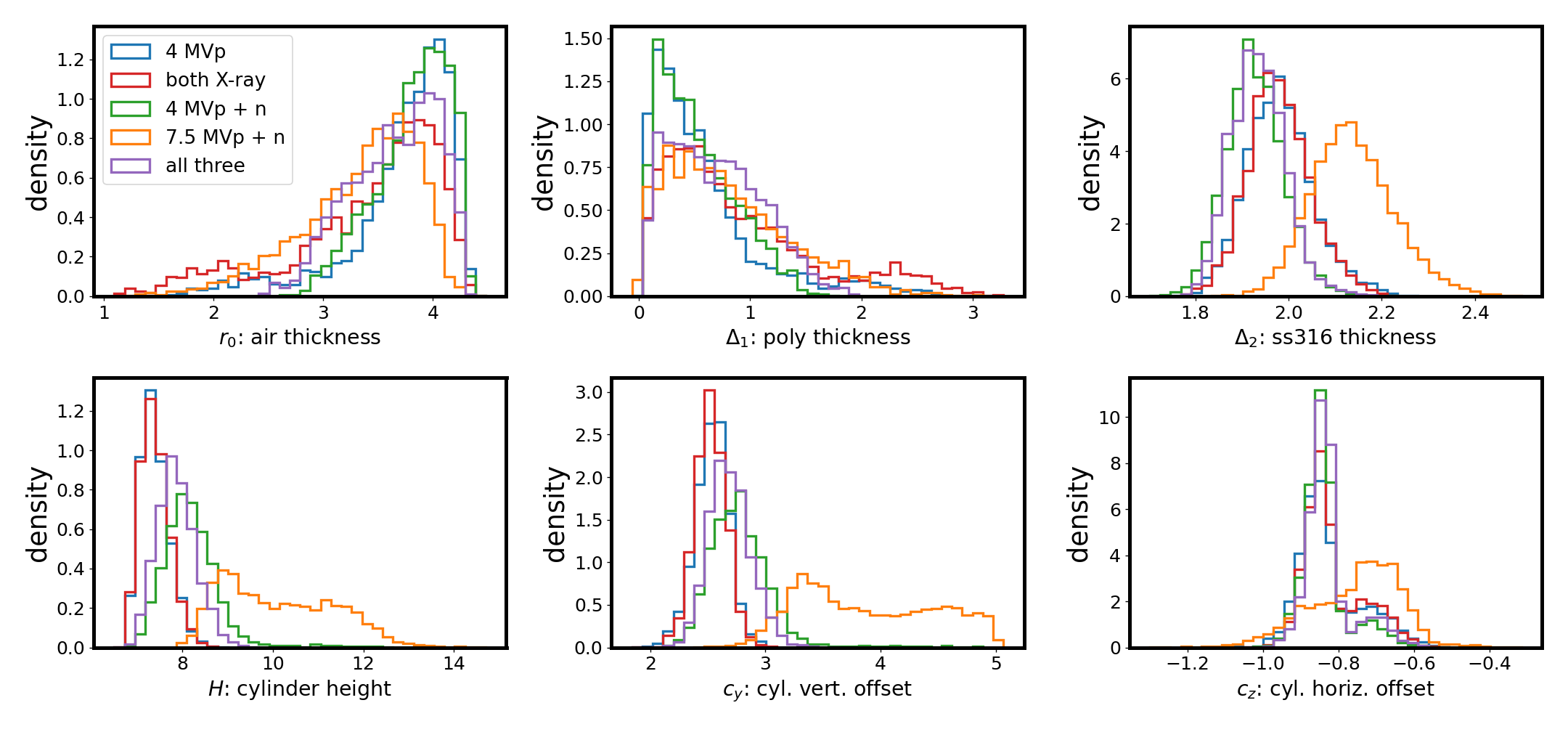}
\caption{One-dimensional posterior marginals for five of the seven inspection
subsets at $30\times30$, one representative chain each, in the format of
Figure~\ref{fig:pdens_res}. The 7.5~MVp-only and neutron-only subsets are
omitted for legibility; both appear in Table~\ref{tab:insp} and
Figure~\ref{fig:cmp_insp}.}
\label{fig:pdens_insp}
\end{figure}

This section details the inspection study summarized in
Section~\ref{ssec:insp}. The three inspections of Table~\ref{tab:modalities}
give seven subsets: each inspection alone, each pair, and all three. We compare
them at $30\times30$, the native resolution of the neutron detector, in
Table~\ref{tab:insp} and Figures~\ref{fig:cmp_insp} and~\ref{fig:pdens_insp}.
The all-three row is the configuration of Section~\ref{ssec:demo_neutron}.

Figure~\ref{fig:cmp_insp} shows first that every subset lies on the same
ridge. Adding a second or third inspection shortens the credible region along
the ridge but does not rotate it or break the degeneracy.

\begin{table}[h!]
\centering
\caption{Inspection study at $30\times30$, weighted likelihood. $r_1$ is the posterior median with its $90\%$ credible interval,
$\mathrm{sd}(r_1)$ is the posterior standard deviation, and $\kappa$ is the
square-root condition number of Section~\ref{ssec:ridge}. Nominal $r_1 = 4.200$, $\Delta_1 = 0.000$, $\Delta_2 = 2.400$,
$H = 7.620$~cm. The 4~MVp and both X-ray rows come from this study's own chains,
so they differ slightly from the $30\times30$ rows of Table~\ref{tab:weighting}, which come from the resolution study.}
\label{tab:insp}
\small
\begin{tabular}{lccccc}
\toprule
inspections & $r_1$ (90\% CI) & $\mathrm{sd}(r_1)$ & $\Delta_2$ & $H$ & $\kappa$ \\
\midrule
4 MVp                  & 4.322 [4.126, 4.415] & 0.089 & 1.976 &  7.345 & 11.4 \\
7.5 MVp                & 4.123 [3.855, 4.384] & 0.169 & 2.189 &  7.404 & 13.6 \\
neutron                & 4.393 [3.988, 8.405] & 1.385 & 2.002 & 10.228 &  2.8 \\
\midrule
both X-ray             & 4.317 [4.114, 4.397] & 0.091 & 1.982 &  7.334 & 11.0 \\
4 MVp + neutron        & 4.347 [4.183, 4.419] & 0.068 & 1.925 &  8.103 & 16.2 \\
7.5 MVp + neutron      & 4.122 [3.925, 4.345] & 0.129 & 2.131 & 10.018 &  9.0 \\
\midrule
all three              & 4.353 [4.182, 4.420] & 0.067 & 1.933 &  7.832 & 14.1 \\
\bottomrule
\end{tabular}
\end{table}

The neutron-only posterior is very broad. Its credible interval on $r_1$
spans $[3.99, 8.41]$~cm, a posterior standard deviation of $1.38$~cm, an
order of magnitude larger than for the photon-only subsets. It also has a
second, well-separated lobe at large $\Delta_1$, clearly visible in
Figure~\ref{fig:cmp_insp}. This lobe appears in all five chains, albeit with
different weights, so it is not an artifact of the chain shown. Since the
comparison is at a common $30\times30$, every inspection supplies the same
$900$ pixels. The difference comes instead from the neutron radiograph's much
poorer counting statistics, visible as the grain in the top-right panel of
Figure~\ref{fig:data3}, and from the weaker contrast between polyethylene and
stainless steel at $14.1$~MeV. The X-rays gain a further advantage in pixel
count only at the finer resolutions, which the neutron detector cannot reach.

The height is where the two modalities disagree systematically. The
photon-only subsets return $H$ between $7.33$ and $7.40$~cm, and every subset
with neutron data returns a larger value. Neutron alone and the two neutron
pairs run from $8.10$ to $10.23$~cm, and all three together give $7.83$~cm, as discussed below.
The nominal height, $7.62$~cm, lies between the two groups. The likely
explanation is that the object as measured is not the object as modeled. The
cylinder rested on a pedestal, and the neutron radiograph registers this extra
material below the object. A forward model that knows only a finite cylinder
can account for it only by making the cylinder taller. The neutron panel of
Figure~\ref{fig:data3} indeed shows structure along the lower edge that the
X-ray panels do not. This illustrates the point made at the start of
Section~\ref{sec:results}. The posterior does not fail to find the height. It
reports the height of the object that the model is able to describe.

Figure~\ref{fig:pdens_insp} shows the comparison parameter by parameter, in
the format of Figure~\ref{fig:pdens_res}. The height panel splits the subsets
into the same two groups. The photon-only posteriors form a narrow peak near
$7.3$~cm, and every subset that includes the neutron lies to the right of it
and is broader. The radii show no such grouping. The $r_0$ and $\Delta_1$
marginals overlap heavily, with the per-subset medians of $r_0$
interleaving between $3.44$ and $3.87$~cm.

The 7.5~MVp-plus-neutron posterior reaches the edge of the prior box in $c_y$,
and its $H$ marginal reaches $15$~cm, though it stays well inside the $20$~cm
bound on that parameter. Its row in Table~\ref{tab:insp} is therefore set
partly by the prior box rather than by the data alone, and should be read with
that caveat.

Combining all three inspections gives $H = 7.83$~cm, the closest any subset
comes to the nominal value. The X-ray and neutron biases in $H$ have opposite
signs, so combining the data partly cancels them. For $r_1$ the picture is
different. Every subset with X-ray data agrees to within about $0.2$~cm, and
adding the neutron changes the answer very little. It narrows the credible
interval by only about a fifth, from $0.29$ to $0.24$~cm for 4~MVp, $0.53$ to
$0.42$ for 7.5~MVp, and $0.28$ to $0.24$ for the X-ray pair. Overall, the
neutron adds little to the radii, and it moves the height, albeit partly
because of the pedestal.

\section{A second target: the polyethylene annulus}
\label{sm:poly}

This section complements Section~\ref{ssec:poly} with the log-posterior grid,
the inspection subsets and the resolution study for the polyethylene annulus,
and a few further details.

\subsection{Log-posterior grid and inspection subsets}
\label{sm:poly_ridge}

\begin{figure}[h!]
\centering
\begin{minipage}{0.40\textwidth}
\includegraphics[width=\textwidth]{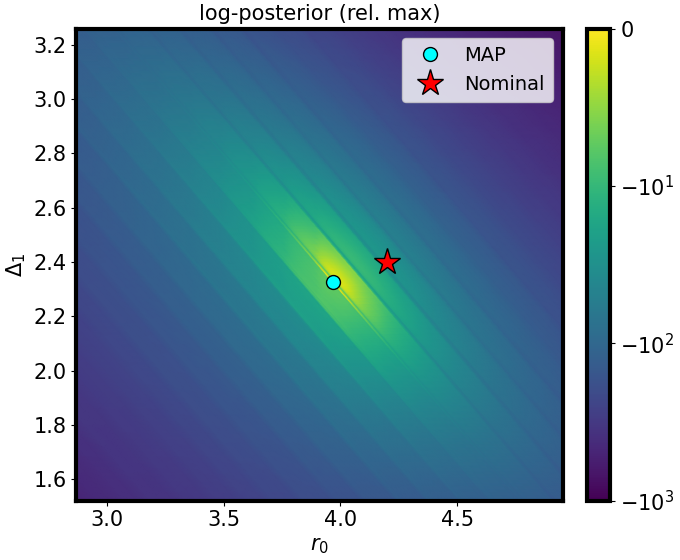}
\end{minipage}\hspace{0.05\textwidth}
\begin{minipage}{0.40\textwidth}
\includegraphics[width=\textwidth]{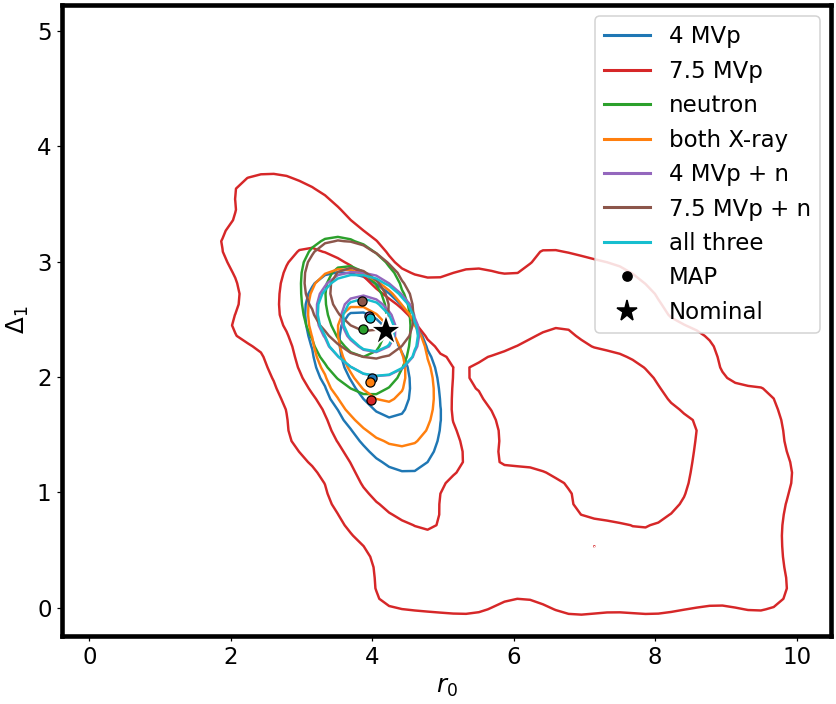}
\end{minipage}
\caption{Poly target under the unweighted likelihood used for it in
Section~\ref{ssec:poly}. Left: exact log-posterior on a grid in
$(r_0,\Delta_1)$ for both X-ray inspections at $120\times120$, with the other
parameters at the joint MAP. The circle marks the MAP and the star the nominal
configuration. Right: the seven inspection subsets at $30\times30$, at the
$50$ and $90\%$ credible levels, one representative chain each.}
\label{fig:poly_ridge}
\end{figure}

Figure~\ref{fig:poly_ridge} (left) repeats for the polyethylene annulus the exact
grid evaluation of Figure~\ref{fig:ridge_grid}. For the steel annulus the
log-posterior stays close to its maximum along a long narrow ridge, so the data
fixes only the sum $r_1$. Here it falls away in every direction from a single
maximum, so $r_0$ and $\Delta_1$ are each well determined on their own. The
right panel shows the credible regions of the seven inspection subsets. Apart
from 7.5~MVp alone, which is broad and reaches far along $r_0$, every subset
gives a compact region near the nominal configuration, without the elongation
of the steel case (Figure~\ref{fig:cmp_insp}).

\subsection{Resolution study}
\label{sm:poly_res}

\begin{figure}[h!]
\centering
\includegraphics[width=0.6\textwidth]{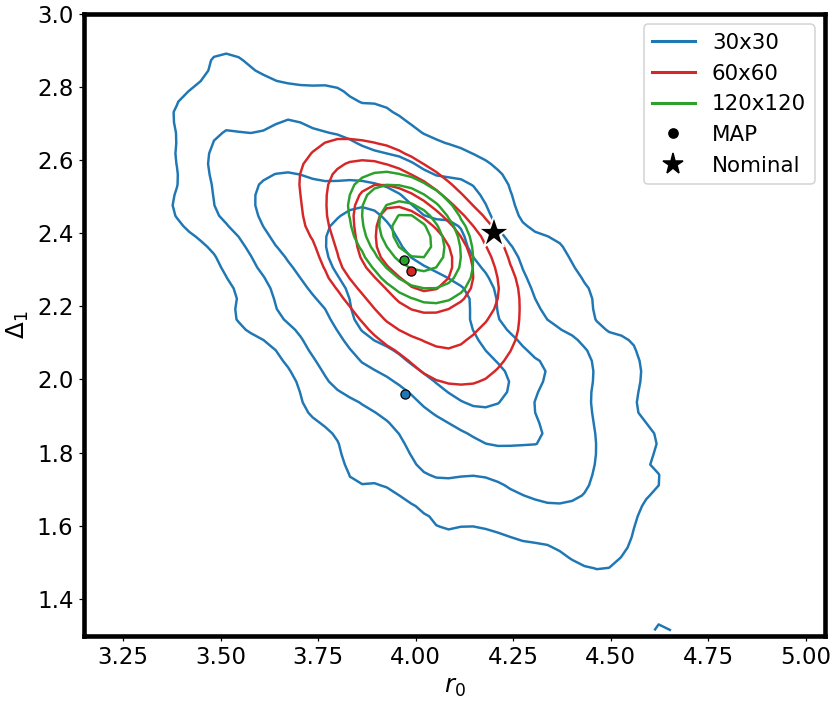}
\caption{Poly target, unweighted, both X-ray inspections at three detector
resolutions, one representative chain each, at the $25$, $50$, $75$ and $90\%$
credible levels.}
\label{fig:poly_res}
\end{figure}

Under the unweighted likelihood the posterior contracts monotonically with
detector resolution (Figure~\ref{fig:poly_res}). For the two X-ray inspections
the median of $\Delta_1$ moves $2.198 \to 2.345 \to 2.390$ across $30\times30$,
$60\times60$ and $120\times120$, against a nominal $2.400$. Unlike in the steel
case, the posterior contracts in both directions rather than only along a
ridge, which again reflects the absence of the degeneracy
(Section~\ref{ssec:poly}).

\subsection{Further details}
\label{sm:poly_more}

In the comparison of $\kappa$ between the two targets
(Section~\ref{ssec:poly}), the one steel configuration that falls in the poly
range is neutron-only. Its low $\kappa$ has a different cause. That posterior
is broad in both directions at once, so the two radii are equally poorly
determined rather than both well determined (Section~\ref{sm:insp}).

Under the weighted likelihood the poly posterior often runs into the prior
bounds. The fraction of posterior mass within $2\%$ of a bound on the four
shape parameters is at most $2.4\%$ in all seven configurations under the unweighted
likelihood. Under the weighted one it exceeds $5\%$ in six of them, reaching $29\%$ against $\Delta_1 = 5$~cm for all three inspections and $32\%$
against $r_0 = 10$~cm for neutron alone. Such values are set by the prior box
rather than by the data, so Table~\ref{tab:poly} shows these configurations
for completeness but the text does not quote them as results.

We also tried two further weightings on this target, one mildly favoring the
signal, with a weight ratio of $36\times$ against the production $2{,}601\times$,
and one favoring the background. Neither is usable. The first inflates the
object and runs into the upper bounds, while the second shrinks it and runs
into the lower bounds.

\end{document}